\documentclass[letterpaper,twocolumn,10pt]{article}
\usepackage{usenix}

\usepackage{tikz}

\usepackage{filecontents}
\usepackage{amsmath,amssymb,eucal,amsthm}
\usepackage{graphicx} 
\usepackage{placeins}
\usepackage{cleveref}
\usepackage{tikz}
\usetikzlibrary{positioning, arrows.meta, calc, shapes.arrows}
\usepackage{booktabs} 
\usepackage{makecell}
\usepackage{subcaption}
\usepackage{float}
\usepackage{threeparttable}
\usepackage{wasysym}
\usepackage{algorithm,algpseudocode}

\newtheorem{theorem}{Theorem}

\begin{document}


\title{\Large \bf SD-JWCom: Efficient JSON Web Commitment for Selective Disclosure \\ with Proof Non-Transferability}

\author{
{\rm Lun Chai}\\
Shanghai Jiao Tong University
\and
{\rm Dong Mei}\\
Shanghai Jiao Tong University
\and
{\rm Kaixuan Wang}\\
Shanghai Jiao Tong University 
\and
{\rm Yue Li}\\
Peking University
\and
{\rm Lei Wang}\\
Shanghai Jiao Tong University
}

\maketitle

\begin{abstract}

The IETF JOSE framework provides the classical security properties, Confidentiality, Authenticity and Non-repudiation for JSON-formatted data. However, it does not guarantee one arising and critical security requirement in practice, \textit{i.e.}, Selective Disclosure. 
This paper formalizes a cryptographic primitive, JSON Web Commitment (JWC), with the goal of protecting Selective Disclosure and Proof Non-transferability of JSON-formatted data, for extending the JOSE framework. We revisit existing related solutions including SD-JWT and BBS+ signatures, and highlight potential gaps from two aspects: the privacy of the JSON structural metadata (\textit{i.e.}, the nesting structure, attribute semantics, and the actual number of elements at each level) is not fully guaranteed; and the proof non-transferability is not satisfied. Thus, we devise a concrete JWC scheme \textbf{SD-JWCom} that simultaneously achieves the following properties: (1) semantic integrity preservation for disclosed claims; (2) privacy preservation for both the structural metadata and the value of undisclosed fields; and (3) proof non-transferability. Moreover, we have conducted experiments of SD-JWCom and verified its computational efficiency and communication overhead, which demonstrates it is well suited for practical applications such as EUDI and A2A scenarios.


\end{abstract}

\section{Introduction}

In modern web architectures, \textit{JavaScript Object Notation} (JSON) serves as a ubiquitous data interchange format for interoperable communication across disparate application domains~\cite{brayJavaScriptObjectNotation2017}. 
During the exchange of JSON-formatted messages, cryptographic mechanisms are typically employed to guarantee fundamental security properties: confidentiality, authenticity and non-repudiation. To fulfill these security requirements, the \textit{Internet Engineering Task Force} (IETF) has standardized the \textit{JSON Object Signing and Encryption} (JOSE) framework~\cite{JavascriptObjectSigning} including \textit{JSON Web Signature} (JWS)~\cite{jonesJSONWebSignature2015} and \textit{JSON Web Encryption} (JWE)~\cite{jonesJSONWebEncryption2015}. It provides protocol designers with a flexible suite of cryptographic primitives to secure JSON payloads.

JSON in distributed systems and secure communication protocols serves two main categories: First, it acts as a carrier for trusted digital identity credentials. For instance, the \textit{OpenID Connect} (OIDC)~\cite{Siriwardena2020} and the \textit{European Digital Identity} (EUDI) framework, leverage \textit{JSON Web Tokens} (JWTs) for verifiable credentials, which secured by JWS and conveying server-issued user claims. Second, JSON serves as a standardized payload for structured data exchange. In applications such as the \textit{Coalition for Content Provenance and Authenticity} (C2PA)~\cite{ContentCredentialsC2PA} framework, \textit{Common Data Services} (CDS) systems, and HTTP Message Signatures (RFC 9421)~\cite{backmanHTTPMessageSignatures2024} protocols, JSON provides a standardized representation for structured application data. 


When presenting JWTs or JSON data to different applications, holders typically prefer to disclose only the claims strictly necessary to the purpose. For nesting formatted JSON data, all other key-value pairs and structural details must be kept hidden. Neither the JOSE-standard signature mechanism nor encryption algorithms provide the necessary properties to enable selective disclosure: standard digital signatures demand full plaintext for verification, forcing all-or-nothing disclosure, while traditional encryption ensures confidentiality but lacks the cryptographic binding to prove decrypted claims belong to the same credential. Compared with them, the cryptographic commitment schemes are better suited for selective disclosure, allowing users to prove the correctness of disclosed claims without compromising credential integrity or exposing irrelevant private data.


Considering verifiers may leak users' sensitive information across diverse application scenarios, we introduce that the selective disclosure of private data must preserve one security notion \textbf{Non-transferability}. It requires as follows. The proof of private data is valid only for the targeted verifier during the current interaction session. Once the session ends, the verifier cannot re-transfer the proof or even maliciously tweak it to any other third party. This is typically achieved via the cryptographic approach \textit{Designated Verifier Proof} (DVP) scheme~\cite{10.1007/3-540-68339-9_13}, which binds proof to the designated verifier's public key, grants the verifier with the ability to simulate valid proofs independently, making it impossible to convince a third party of the proof's validity.

It is critical to practical applications. For instance, in EUDI, it effectively prevents the verifiers from colluding to collect or resell users' attributes beyond authorized permissions. In JSON-based \textit{Agent-to-Agent} (A2A) ecosystems, non-transferability property binds the validity of the disclosed data to a single, authorized interaction, eliminates the risk of personal information abuse; especially when users delegate access to their data to multi-agent systems which rely on intermediary nodes. It separates data possession from authorization, makes the received or intercepted proofs cannot be reused by unauthorized nodes to execute replay attacks. 

\begin{figure}[t]
  \centering
\includegraphics[scale=0.32]{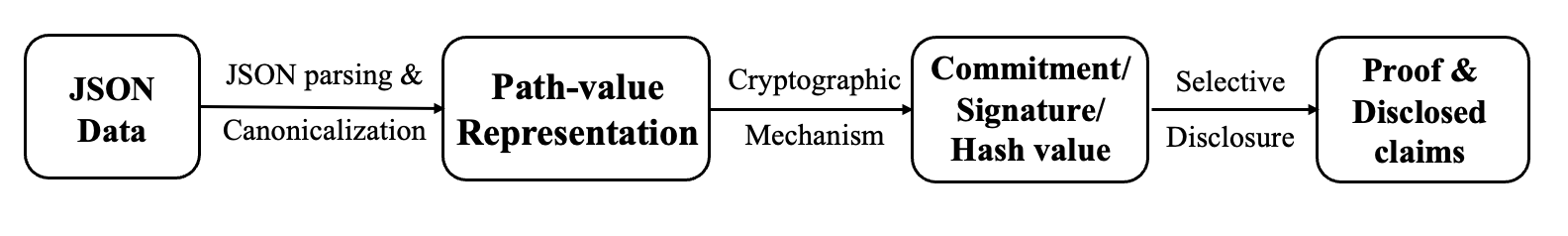}
 \caption{The process of JSON data selective disclosure.}
    \label{Figure:json_flow}
\end{figure}

In general, the selective disclosure process for JSON documents is illustrated in \cref{Figure:json_flow}. The nesting JSON file is first mapped into individual statements suitable for selective disclosure, then the cryptographic schemes is executed to generates proof for disclosed claims. 
There are several methods which support selective disclosure for JSON-format data, \cite{VerifiableCredentialsImplementation} provides the primarily following categories: (1) \textbf{Hashed values}: each claim value is created by hashing the actual value with a different nonce. A representative scheme of this approach is the \textit{Selective Disclosure for JWT} (SD-JWT) specification which adopted by EUDI~\cite{fettSelectiveDisclosureJSON2025}. (2) \textbf{Selective Disclosure Signatures}: these signatures allow holders to disclose only the claims required by a verifier, rather than all the claims. The typical example of this is the BBS+ signature~\cite{DataIntegrityBBS, lookerBBSSignatureScheme2023} which has been officially integrated into the W3C standardization framework. (3) Atomic Claim Objects: these are data objects which consist of a single claim. Several other categories of methods have also been proposed in the context of \cite{ietf-jose-json-web-proof-13}, such as Merkle disclosure proofs~\cite{saramagoPrivacyPreservingTransparentCertification2023} or \textit{Zero-Knowledge Proofs} (ZKP)~\cite{fettSelectiveDisclosureJSON2025,babelBringingDataMinimization2023}. 

After revisiting these methods, we find that none of these provide non-transferability: the verifier can re-transfer the salt or the proof to convince any third party. In view of their widespread adoption, we focus on two methods of these: SD-JWT and the BBS+ signature.

SD-JWT protects key-value pairs and the actual number of claims with salted hashes and decoy digest, respectively. However, the decoy mechanism only naively obscures the number of sibling claims, failing to achieve zero-knowledge of structure metadata. In contrast to SD-JWT, BBS+ signature is a pairing-based multi-message signature scheme, when applied to JSON data, it is necessary to first convert the JSON data into claims which suitable for selective disclosure, typically leverages \textit{JSON for Linked Data} (JSON-LD) format to map them into a set of flatten statements \cite{DataIntegrityBBS}. However, the process of canonicalization leads to significant data expansion and generates some structural artifacts which is a potential source of data leakage.


To address the aforementioned challenges, we propose a novel approach for efficient selective disclosure of JSON data while preserving the privacy of undisclosed data and structural metadata. Firstly, we design a specific construction \textbf{Path-Tree} for JSON structure, which transforms the nesting relationship into a set of path value and preserves the privacy of nested details and the actual number of claims in JSON. Then we present a general multi-message commitment scheme \textbf{SD-JWCom} that can be used JSON primitive value and path to achieve the selective disclosure. More importantly, SD-JWCom satisfies proof Non-transferability and can be transformed into a DVP under a non-interactive protocol.  

We compare the properties and performance with SD-JWT and BBS+ signature along six properties: (1). Privacy-preserving, protects JSON structural metadata and attribute value from leakage; (2). Non-transferability, the verifier cannot transfer it to convince third parties; (3). Unforgeability, no adversary can forge a valid proof accepted by an honest verifier; (4). Unlinkability, multiple presentation sessions cannot be linked to the same subject; (5). Efficiency, represents the presenting and verification latency; (6). Compatibility, measures the flexibility in different deployment scenarios.

As \cref{tab:perf2} shows, SD-JWCom achieves two important security properties for selective disclosure beyond those provided by SD-JWT and BBS+: non-transferability and privacy-preserving, protecting the original sensitive structure metadata and attribute value while preventing the leakage of the holder's privacy to a third parties. In terms of efficiency, both selective disclosure proof generation and verification of SD-JWCom require only millisecond-level execution time. Compared to SD-JWT and BBS+ signature, SD-JWCom achieves a favorable trade-off among proof size and computation cost. 

For practical deployment, SD-JWCom supports the flexible selection of hash functions and elliptic curves based on scenario requirements. Its application credential protocol (the JDC protocol) achieves minimal deployment overhead by utilizing custom HTTP header extensions, entirely avoiding the need to modify underlying TLS libraries, which makes it particularly well suited for EUDI and A2A scenarios, and we analyze its applicability in \cref{sec:Application}.

\begin{table}[htbp]
\centering
\begin{threeparttable}
\caption{Feature comparison of SD-JWT, BBS+ and our scheme.}
\begin{tabular}{lccc}
    \toprule
    Feature&SD-JWT&BBS+&SD-JWCom\\
    \midrule
    Privacy Preservation&$\LEFTcircle$&$\LEFTcircle$&$\CIRCLE$\\
    Non-Transferability&$\Circle$&$\Circle$&$\CIRCLE$\\  Unforgeability&$\CIRCLE$&$\CIRCLE$&$\CIRCLE$\\
    Unlinkability&$\LEFTcircle$&$\CIRCLE$&$\LEFTcircle$\\
    Efficiency&$\CIRCLE$&$\LEFTcircle$&$\CIRCLE$\\
    Compatibility&$\CIRCLE$&$\LEFTcircle$&$\CIRCLE$\\
  \bottomrule
  \label{tab:perf2}
\end{tabular}
\begin{tablenotes}
\item [1]$\CIRCLE$: fully satisfies the indicator and the complexity is $O(\mathrm{log}\ n)$; $\LEFTcircle$: either the complexity is linear with $N$, or the scheme only partially meets the property and depends on auxiliary mechanisms; $\Circle$: Do not provides the property.
\end{tablenotes}
\end{threeparttable}
\end{table}

\subsection{Our Contributions}
In summary, our contributions in this paper are as follows.

$\bullet$ We propose \textit{JSON Web Commitment} (JWC), a cryptographic primitive for the privacy preservation and selective disclosure of JSON data. It fulfills the missing capabilities of JOSE in the context of privacy-preserving identity authentication, and hence has potential to serve as an extension to the JOSE architecture.
 
$\bullet$ To achieve a concrete JWC scheme, we design a novel construction \textbf{Path-Tree} for JSON nested structure, which securely transforms the original structural metadata into a set of path value. Then we propose a general multi-message commitment scheme \textbf{SD-JWCom} to achieve selective disclosure for JSON value and non-transferability. The commit time complexity of SD-JWCom is $O(N)$ where $N$ is the number of JSON values. The proof size as well as the proof generation and verification time grow linear with $m$, the number of selective disclosure claims.   

$\bullet$ We apply the SD-JWCom scheme to the credential protocol that ensures user's autonomy without compromising the credential's authenticity and data integrity. By integrating the JOSE architecture and the RFC 9421 (HTTP Message Signatures) standard~\cite{backmanHTTPMessageSignatures2024}, our scheme achieves seamless integration with the HTTP protocol without any modifications to the underlying TLS infrastructure.

$\bullet$ We analyze the practical utility of the SD-JWCom scheme in EUDI and the A2A networks and fully implement it. We collect experimental data and evaluate the competitive performance of SD-JWCom through comparative analysis with SD‑JWT and BBS+. When $m$ is set to 100, SD-JWCom achieves a 51$\%$ reduction in proof size over SD‑JWT and a $2\times$ speedup in proof generation and verification over BBS+, which indicates it achieves favorable trade-off between proof size and computation cost, well suitable for resource-constraint devices.

\subsection{Related Work}

\textbf{Hashed values schemes}: These mechanisms are primarily based on salted hashes and Merkle tree. Specifically, SD-JWT achieves selective disclosure by hashing each claim with a random salt, ensuring efficiency for mobile and high-concurrency environments ~\cite{fettSelectiveDisclosureJSON2025}. To prevent disclosure of the original number of claims or array elements, SD-JWT employs a decoy mechanism; these decoy entries are typically generated by computing the hashes of random values. Compared to standard JWTs, the storage requirements increase by a factor of 2 to 3, and the size of an SD-JWT grows linearly with the number of its claims $N$~\cite{wu2025selective}. To prevent the replay attack and bind credentials to specific verifiers, SD-JWT relies on an auxiliary construct, the Key Binding JWT (KB-JWT), which binds the verifier through a digital signature. The resulting presentation remains inherently transferable and publicly verifiable, It fails to prevent malicious or colluding verifiers from disclosing the holder's identity attributes to unauthorized third parties.
The recently proposed \textit{Compact and Selective Disclosure for Verifiable Credentials} (CSD-JWT) compresses the size of SD-JWT~\cite{11391779}, when handling large or complex JWTs, the communication overhead becomes significantly larger than that of signature-based schemes. As for the Merkle tree approach~\cite{saramagoPrivacyPreservingTransparentCertification2023}, it has recently been proposed as a possible implementation mechanism for JSON Web Proofs (JWP)~\cite{ietf-jose-json-web-proof-13}. This approach is not friendly to the protection of the JSON structure. 

\noindent \textbf{Selective disclosure signature schemes}: These approaches primarily consist of paring-based $q$-Strong Diffie-Hellman (DH) BBS+ signatures~\cite{10.1007/978-3-031-30589-4_24}, Strong RSA-based CL signatures~\cite{camenischDesignImplementationIdemix2002,camenischSignatureSchemes2004,nontransferAnonmous} and the Lysyanskaya–Rivest–Sa-hai–Wolf (LRSW) assumption-based PS signatures~\cite{10.1007/978-3-319-29485-8_7}. These schemes support selective disclosure of messages, enable an issuer signs a set of messages within a single signature, while a holder can subsequently generate a zero-knowledge proof that selectively reveals only a chosen subset of the signed messages. Among these schemes, we focus on BBS+ signature which achieves constant signature size and perfect presentation unlinkability. However, BBS+ does not provide non-transferability for selective disclosure proofs, and suffer from substantial bottlenecks for bilinear pairing operations and zero-knowledge proof~\cite{buldiniBenchmarkingSelectiveDisclosure2025}, which more expensive than ordinary elliptic-curve scalar multiplications; Furthermore, BBS+ signature scheme requires system to support a pairing-friendly elliptic curve such as BLS12-381, which makes it incompatible with systems currently using RSA or ECDSA. 


\noindent \textbf{JSON-LD}: As a W3C recommendation for representing Linked Data in JSON and provides a bridge between the JSON data model and the \textit{Resource Description Framework} (RDF) data model ~\cite{JSONLD11b}, It extends original JSON file with semantic constructs such as @context, @id, and @type, which define mappings between JSON properties and RDF resources, predicates, and types, respectively. Through this mapping, structured JSON documents can be interpreted as RDF graphs while remaining valid JSON format. However, RDF-based processing of JSON data typically requires conversion to RDF via JSON-LD, then followed by RDF dataset canonicalization, which introduces significant computational overhead and discards native JSON characteristics such as key ordering and array semantics. Moreover, many structural artifacts used to express JSON data that might leak structural information (nesting, map, or array position, etc.) about undisclosed data, which need to mitigated via additional cryptographic schemes \cite{arnoldRDFDatasetCanonicalization}.

\section{Background}
\label{sec:Background}

\subsection{JavaScript Object Notation (JSON)}

\begin{figure}[ht!]
  \centering
\includegraphics[scale=0.5]{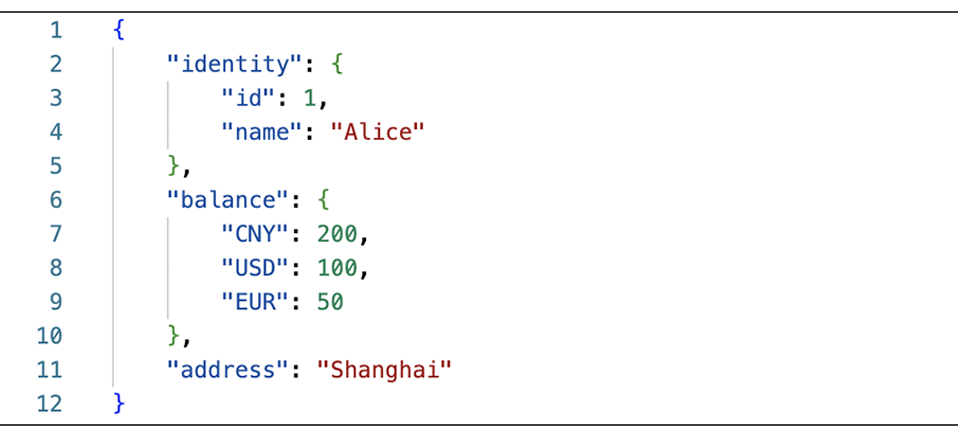}
  \caption{An example for parsing the JSON, describing an object with identity, balance, and address of different types into an AST.}
  \label{Figure:JSON}
\end{figure}

JSON is a standardized format that employs JavaScript syntax for the representation of structured information (e.g. ~\cref{Figure:JSON}). Its supported primitive data types include numbers (represented as IEEE 754 double-precision floating-point values), booleans, strings, and the null value. Furthermore, JSON accommodates nested recursive data structures, including arrays and objects, which are capable of storing values of arbitrary types. This nesting capability enables the compact representation of complex data in a form that is both machine-readable and human-readable. 

Standard JSON parsing mechanisms generally employ a top-down approach to transform the data into a hierarchical tree structure, which is known as an \textit{Abstract Syntax Tree} (AST) \cite{JSONASTSmithy}. In the JSON AST, every node represents a distinct semantic unit, where leaf nodes denote the specific values contained in the JSON payload. This structure comprehensively captures the original nesting relationship, data ordering, literal representations, and numerical precision of the original data.


\subsection{JSON Signing and Encryption (JOSE)}

The \textit{JSON Object Signing and Encryption} (JOSE) framework is a suite of cryptographic standards specifically tailored for JSON data. Comprising a series of IETF RFCs, its core specifications include: \textit{JSON Web Signature} (JWS) for digital signatures, \textit{JSON Web Encryption} (JWE) for data confidentiality, \textit{JSON Web Key} (JWK) for cryptographic key representations~\cite{jonesJSONWebKey2015}, and \textit{JSON Web Algorithms} (JWA) for standardized algorithm identifiers~\cite{jonesJSONWebAlgorithms2015}. Collectively, these specifications establish a robust and modern security layer for JSON-based data exchange.

The definition of JWS, JWK, JWE and JWA are presented in \cref{def1}

\subsection{Commitment Scheme}

A Cryptographic commitment enables an entity commit to a specific value without revealing it, subsequently making the commitment public. Once committed, the scheme ensures the value cannot be changed before it is eventually disclosed. 

\noindent \textbf{Definition 1.} A Commitment Scheme (for a message space $M$) is defined by three algorithms:

$\bullet$ $\mathrm{Setup}(1^\lambda)\rightarrow(ck,vk)$: generates $(ck,vk)$ for commitment and verification, respectively (where $ck = vk$ in a publicly setting).

$\bullet$ $\mathrm{Commit}(m,ck,r)\rightarrow (C,d)$: takes the commitment key $ck$, a message $m$ and randomness $r$ as input, outputs a commitment $C$ and an auxiliary opening information $D$.

$\bullet$ $\mathrm{Open}(C,d,vk,m')\rightarrow 0/1$: takes $vk$, the commitment $C$, a claimed message $m'$, and the opening value $d$, outputs a decision (typically $1$ or $0$) on whether $m'$ is accepted as a valid opening of the commitment $C$.

\noindent \textbf{Definition 2.} A commitment scheme $(\mathrm{Setup, Commit, Open})$ is secure if it satisfies the following properties:

\noindent \textbf{Correctness.} A commitment scheme is correct if for a commitment $C\leftarrow \mathrm{Commit}(m,ck)$ and all $m\in M$, $$\Pr \left[ \mathrm{Open}(C,d,vk,m)=1:\
\begin{array}{l} 
(ck,vk) \leftarrow \text{Setup}(1^\lambda) \\ 
(C, d) \leftarrow \mathrm{Commit}(m,ck) 
\end{array} 
\right] 
=1.$$

\noindent \textbf{Binding.} A commitment scheme is binding if for any PPT adversary $\mathcal{A}$, $$\Pr \left[ (b_0 = b_1=1):\
\begin{array}{l} 
(ck,vk) \leftarrow \text{Setup}(1^\lambda) \\ 
(C, d,m_0,m_1) \leftarrow \mathcal{A}(\text{ck}) \\ 
b_0 \leftarrow \text{Open}(vk, C, m_0,d) \\ 
b_1 \leftarrow \text{Open}(vk, C, m_1,d) 
\end{array} 
\right] 
\leq \text{negl}(\lambda)$$

\noindent \textbf{Hiding.} A commitment scheme is Hiding if for any PPT adversary $\mathcal{A}=(\mathcal{A}_1,\mathcal{A}_2)$,
$$\Pr \left[ (b^* = b'):\
\begin{array}{l} 
(ck,vk) \leftarrow \text{Setup}(1^\lambda) \\ 
(r,m_0,m_1) \leftarrow \mathcal{A}_1(\text{ck})\\
\  \ \ \ \ b^* \overset{\$}{\leftarrow}\{0,1\}  \\ 
C,d\leftarrow \text{Commit}(\mathrm{ck},r, m_b) \\
b'\leftarrow \mathcal{A}_2(r,C,d)
\end{array} 
\right] 
\leq \frac{1}{2}+\text{negl}(\lambda)$$

\subsection{Selective Disclosure}

 Suppose $\mathcal{C}$ denotes a set consisting of $n$ claims value as $\mathcal{C}=\{v_1,\cdots,v_n\}$, where $v_i$ is the $i$-th value; $S\subset\{1,\cdots,n\}$ denotes the set of indices corresponding to the values selected for disclosure. Let $\mathcal{C}=(\mathcal{C}_S,\mathcal{C}_{\tilde{S}})$ where $\mathcal{C}_s=\{v_i|i\in S\}$ and $\mathcal{C}_{\tilde{S}}=\{v_i|i\notin S\}$.

\noindent \textbf{Definition 3.} Selective disclosure is a mechanism that allows the prover to disclose only a subset of claims $\mathcal{C}_S$ to a verifier while providing a verifiable proof that the disclosed values are correct with respect to $\mathcal{C}$, without revealing any additional information about $\mathcal{C}_{\tilde{S}}$.

The selective disclosure mechanism must adhere to the principle of data minimization, which restricts disclosure to only the information necessary to meeting the verifier’s requirements. The verifier is able to independently evaluate the correctness and integrity of the disclosed claims without requiring access to $\mathcal{C}$.

\subsection{Designated Verifier Proof System}

\noindent \textbf{Definition 4.} A Designated Verifier Proof (DVP) system enables a prover to convince a designated verifier of the membership of an element $e$ belongs to a language $\mathcal{L}$. Formally, a DVP for language $\mathcal{L}$ consists of the following probabilistic polynomial-time (PPT) algorithms \cite{kudlaNoninteractiveDesignatedVerifier2005}.

$\bullet$ $\mathrm{KeyGen}(1^\lambda)\rightarrow (sk,pk
)$: takes a security parameter $(1^\lambda)$ and outputs secret/public key pairs $(sk,pk$. Both the prover and the designated verifier independently generate secret/public key pair respectively.

$\bullet$ $\mathrm{Prove}(sk_p,pk_v,e)\rightarrow \pi$: the prover takes the secret key $sk_p$, the designated verifier's public key $pk_v$ and the valid element $e\in \mathcal{L}$ as input, generate the proof $\pi$.

$\bullet$ $\mathrm{Verify}(sk_v,pk_p,e,\pi)\rightarrow 0/1$: The verification algorithm checks the validity of proof $\pi$ for element $e$ through the secret key $sk_v$, the prover's public key $pk_p$, if the check pass, outputs 1; 0 otherwise.

\noindent \textbf{Non-Transferability.} A DVP system is non-transferable if there exists a PPT algorithm $\mathcal{S}$, for any PPT distinguisher $\mathcal{D}$ given the common public input $(pk_p,pk_v,e)$, the proof generated by $\mathcal{S}$ using the designated verifier's secret key is computationally indistinguishable from a proof honestly generated by the prover:
$$|\Pr[D(\pi_{\mathcal{S}})=1]-\Pr[D(\pi_{real})=1]|\le negl(\lambda)$$which $\pi_{\mathcal{S}}\leftarrow \mathcal{A}(pk_p,sk_v,e)$, $\pi_{real}\leftarrow \mathrm{Prove}(sk_p,pk_v,e)$.

\section{JSON Web Commitment (JWC)}

In this section, we propose a general framework JWC, the JSON Web Commitment scheme serves as a specialized commitment scheme designed specifically to commit to JSON structured data. Concretely, the \textit{JSON Web Commitment} (JWC) scheme enables a prover to generate a commitment over the JSON data, and subsequently selectively disclose specific primitives value that correspond to the key names requested by the verifier. 

\subsection{Definition and Security Properties}

\subsubsection{Privacy preservation for JSON structural metadata}

Considering a nested JSON text as an AST, where arrays and objects are rooted at internal nodes, whereas constant values, numbers, and strings are leaves of the tree.

\noindent \textbf{Definition 6. (Structural Metadata of JSON).} Suppose a JSON file can be represented as a JSON AST $T=(V,E)$, For each node $v\in V$, the structural metadata of a node $v$ is a set of structural descriptors that characterizes the nesting path, sibling relationships, value type, and structural constraints (e.g., optionality, cardinality, or required fields) of $v$ within the AST, excludes the actual semantic content value of a leaf node. 

For instance, the structural metadata of leaf node value="Alice" in \cref{Figure:JSON} is:
\{
    key = "name",
    parent = "identity",
    depth = 2,
    path = /."identity"."name",
    sibling = "id",
    child = null
\} where "/" denotes the root node. Although object keys may carry semantic meaning, in this paper we treat them as structural metadata because they identify the position and role of a member within the JSON AST.

In the phase of selective disclosure, any information of structural metadata for unrevealed node must be kept strictly confidential. Thus, the privacy preservation for JSON structural metadata can be formalized into the following three principles:

$\bullet$ \textbf{Topology Hiding}: The verifier must be unable to deduce the nesting depth, branches and parent node of any unrevealed nodes based on the disclosed nodes.

$\bullet$ \textbf{Type Obliviousness}: For any unrevealed nodes, the verifier cannot determine its underlying data type, specifically, the primitive types (strings, numbers, booleans and null) and the structured types (objects and arrays).

$\bullet$ \textbf{Siblings Hiding}: The disclosure of a specific node leaks no information regarding the total number, key names, or presence of other nodes at the same level.

\subsubsection{Definition of JWC}

A JSON Web commitment(JWC) consists of four algorithms: $\mathrm{Setup}$, $\mathrm{Commit}$, $\mathrm{SelectOpen}$ and $\mathrm{Verify}$. Let $\mathcal{J}$ denotes the message data in JSON format, $v_i$ denotes the $i$-th value of $\mathcal{J}$, $ I$ is the set of selective disclosed index.

$\bullet$ \textbf{$\mathrm{Setup}$}$(1^\lambda)\rightarrow (ck,vk)$: It takes the security parameter $\lambda$, generates the commit key $ck$ and verification key $vk$.

$\bullet$ \textbf{$\mathrm{Commit}$}$(ck,\mathcal{J},r)\rightarrow (C,\mathcal{D})$: Generates a commitment to the JSON structured data along with some auxiliary data $\mathcal{D}$ and randomness $r$.

$\bullet$ \textbf{$\mathrm{SelectOpen}$}$(ck,C,\mathcal{J}, I,\mathcal{D})\rightarrow (\pi,\{v_i\}_{i\in I})$: After receiving a disclosure request from the verifier, The prover generates proof based on the specified fields and values to be disclosed. 

$\bullet$ \textbf{$\mathrm{Verify}(vk,C,\{v_i\}_{i\in I},\pi, I,\mathcal{D})\rightarrow 0/1$}: If the verification procedure succeeds, outputs 1; 0 otherwise.

The JSON Commitment scheme used for JWC needs to satisfy the privacy-preservation for JSON structural metadata and JSON values, as well as important features as following:

\noindent \textbf{Binding}: Ensures that after generating the commitment 
$C$, the prover cannot tamper with the data at the designated disclosure positions and still pass verification. That is, for any probabilistic polynomial-time (PPT) adversary $\mathcal{A}$, the probability defined below is negligible.
\[
\Pr\left[
\begin{gathered}
\text{Verify}(vk,C, I, \{v_i\}, \pi,\mathcal{D}) = 1 \\
\land \text{Verify}(vk,C, I, \{v'_i\}, \pi',\mathcal{D})\\
 = 1 \land \exists j \in I \text{ s.t. } v_j \neq v'_j
\end{gathered}
\;\middle|\;
\begin{gathered}
(ck,vk) \leftarrow \text{Setup}(1^\lambda);\\
(\{v_i\}, \{v'_i\}, \pi, \pi') \leftarrow \mathcal{A}(vk)
\end{gathered}
\right]
\]

\noindent \textbf{Completeness}: For any $\{v_i\}_{i\in I}$, the selective disclosed subset $ I$ and the commitment $C$, the proof $\pi$ generated by an honest prover satisfy:$$\Pr[\mathrm{Verify}(pp,C,\mathcal{D},\{v_i\}_{i\in I},\pi, I)=1]=1$$

\noindent \textbf{Knowledge Soundness}: For any PPT adversary $\mathcal{A}$, there exists a PPT extractor $\mathcal{E}$ with access to $\mathcal{A}$'s messages during the protocol, the probability defined below is negligible.
\[
\Pr\left[
\begin{gathered}
\text{Verify}(vk,C, I, \{v'_i\}, \pi^*,\mathcal{D})\\ = 1 \land 
\exists j \in I \text{ s.t. }\\ v_j \neq v'_j \land r^*\neq r\\
\end{gathered}
\;\middle|\;
\begin{gathered}
(ck,vk) \leftarrow \text{Setup}(1^\lambda);\\
(C,\mathcal{D})\leftarrow \text{Commit}(ck,\mathcal{J},r);\\
(\{v_j'\}_{j\in I},\pi^*)\leftarrow \mathcal{A}(vk);\\
r^*\leftarrow \mathcal{E}_{\mathcal{A}}(vk,\pi^*)
\end{gathered}
\right]
\]


\noindent \textbf{Non-Transferability:} The transcript of generating proof $(\pi,\{v_i\}_{i\in I})$ is Non-transferable if for any adversary $\mathcal{A'}$ acting as the verifier, there exists a PPT simulator $\mathcal{S}_\mathcal{A'}'$  that running on the same commitment $C$, produces a simulated view which is indistinguishable from the real one:
\[
\begin{gathered}
  \mathrm{View}\{(\pi,\{v_i\}_{i\in I})\leftarrow\mathrm{SelectOpen}(ck,C,\mathcal{J}, I), \mathrm{Verify}(\pi,\\\{v_i\}_{i\in I},C, I,\mathcal{D})=1:\pi\}
 \approx_c\mathrm{View}\{(\pi',\{v'_i\})\leftarrow\mathcal{S}_2(C, I),\\\mathrm{Verify}(\pi',\{v_i'\}_{i\in I},C, I,\mathcal{D})=1:\pi'\}
\end{gathered}
\]

\noindent Non-transferability ensures that the verifier, who interacts with the prover, cannot re-transfer the resulting protocol transcript to persuade an uninvolved third party of the underlying claim \cite{diraimondoDeniableAuthenticationKey2006}. 

\noindent \textbf{Remark 3.1.} Although Zero-knowledge and non-transferability rely on the simulation paradigm to establish computational or perfect indistinguishability, they target entirely different objectives. Zero-Knowledge property protects the prover's witness against an active verifier during execution, typically formalized via a rewinding simulator. In contrast, non-transferability ensures that the generated transcript cannot be used to convince uninvolved third parties. This is proven by showing that a simulator can independently generate a valid transcript without interacting with the prover.

\subsection{Incorporation to JOSE Framework}

As an extension to the JOSE standard, JWC represents the commitment of JSON message and the selective disclosure proof using
JSON-based data structures. It adopts the JSON Web Encryption (JWE) and the JSON Web Signature (JWS) format to ensure compatibility, this frees JWC from redefining serialization rules, key representations, or algorithm negotiation mechanisms; Instead, it directly reuses the mature components of JOSE and introduces only the minimal functionality components for commitment generation and selective disclosure verification. 

Due to the page limitation, the representation of JWC, along with its generation and verification procedures, will be presented in \cref{sec:serialization}.

\section{SD-JWCom}

In this section, we present a concrete JSON Web Commitment scheme, which we call SD-JWCom. We will introduce our construction to process JSON structure and the commitment scheme in section 4.1 and 4.2, in section 4.3 we prove the security properties and in section 4.4 evaluate the computational complexity of the commitment scheme. 

\subsection{Path-Tree for JSON structure}

To achieve privacy-preserving of JSON structure selective disclosure, we construct a \textbf{Path-Tree} by recursively encoding each JSON field keys of the original JSON text into a hash node. Unlike the bottom-up Merkle tree that relies on sibling nodes, the Path-Tree of JSON is constructed top-down, deriving child nodes sequentially from the root, each node is bound to its parent node and the current field name, then can be transformed into a message sequence suitable for subsequent selective disclosure. The verifier only needs to reconstruct the hash along the path of the target field to verify its location and semantic integrity, without requiring additional sibling-node information. Compared with the decoy-based mechanism of SD-JWT, path-tree fully conceals the number of nodes at each level and the depth information of undisclosed nodes. Moreover, the path-tree construction closely follows JSON parsing, enabling it can be built concurrently with the construction of the JSON AST, this provides more efficient and secure processing of JSON structure than JSON-LD based approaches.

\begin{figure*}[t] 
    \centering
    \resizebox{0.95\textwidth}{!}{
        \begin{tikzpicture}[
    font=\sffamily\small,
    box/.style={draw, minimum width=1.6cm, minimum height=0.6cm, inner sep=3pt},
    val/.style={draw, minimum width=1.4cm, minimum height=0.6cm, inner sep=3pt},
    line/.style={draw, thick},
    arrow/.style={-Stealth, thick},
    dashed_line/.style={draw, dashed, thick}
]
    \begin{scope}[local bounding box=tree]    
        \node[box] (H_root) at (0, 0) {$H$};
        \node[above=0.6cm of H_root] (salt) {$salt$};
        \draw[arrow] (salt) -- (H_root);

        \node[box] (H_bal)   at (0, -1.8)    {$H(\text{``balance''}^+)$};
        \node[box] (H_ident) at (-5.5, -1.8) {$H(\text{``identity''}^+)$};
        \node[box] (H_addr)  at (5.0, -1.8)  {$H(\text{``address''}^+)$};

        \draw[arrow] (H_root.south) -- ++(0,-0.4) -| (H_ident.north);
        \draw[arrow] (H_root.south) -- (H_bal.north);
        \draw[arrow] (H_root.south) -- ++(0,-0.4) -| (H_addr.north);

        \node[box] (H_id)    at (-6.7, -3.6) {$H(\text{``id''}^+)$};
        \node[box] (H_name)  at (-4.3, -3.6) {$H(\text{``name''}^+)$};
        \draw[arrow] (H_ident.south) -- ++(0,-0.4) -| (H_id.north);
        \draw[arrow] (H_ident.south) -- ++(0,-0.4) -| (H_name.north);

        \node[box] (H_cny)   at (-2.3, -3.6) {$H(\text{``CNY''}^+)$};
        \node[box] (H_usd)   at (0, -3.6)    {$H(\text{``USD''}^+)$};
        \node[box] (H_eur)   at (2.3, -3.6)  {$H(\text{``EUR''}^+)$};
        \draw[arrow] (H_bal.south) -- ++(0,-0.4) -| (H_cny.north);
        \draw[arrow] (H_bal.south) -- (H_usd.north);
        \draw[arrow] (H_bal.south) -- ++(0,-0.4) -| (H_eur.north);

        \node[val] (v1) at (-6.7, -5.5) {1};
        \node[val] (v2) at (-4.3, -5.5) {``Alice''};
        \node[val] (v3) at (-2.3, -5.5) {200};
        \node[val] (v4) at (0, -5.5)    {100};
        \node[val] (v5) at (2.3, -5.5)  {50};
        \node[val] (v6) at (5.0, -5.5)  {``Shanghai''};

        \draw[dashed] (H_id.south)   -- (v1.north) node[pos=0.25, left] {$p_1$};
        \draw[dashed] (H_name.south) -- (v2.north) node[pos=0.25, left] {$p_2$};
        \draw[dashed] (H_cny.south)  -- (v3.north) node[pos=0.25, left] {$p_3$};
        \draw[dashed] (H_usd.south)  -- (v4.north) node[pos=0.25, left] {$p_4$};
        \draw[dashed] (H_eur.south)  -- (v5.north) node[pos=0.25, left] {$p_5$};
        \draw[dashed] (H_addr.south) -- (v6.north) node[pos=0.1, right] {$p_6$};
        \foreach \i in {1,...,6} {
            \node[below=0.1cm of v\i] {$v_\i$};
        }
    \end{scope}
    \node[draw, thick, text width=3.8cm, align=left, font=\ttfamily\small, inner sep=10pt, left=1.8cm of tree.west] (json) {
    \{ \\
    \ \ "identity": \{ \\
    \ \ \ \ "id": 1; \\
    \ \ \ \ "name": "Alice" \\
    \ \ \}, \\
    \ \ "balance": \{ \\
    \ \ \ \ "CNY": 200; \\
    \ \ \ \ "USD": 100; \\
    \ \ \ \ "EUR": 50; \\
    \ \ \}, \\
    \ \ "address": "Shanghai"  \\
    \}
    };
    \node[single arrow, draw=none, fill=gray!30, minimum height=1.3cm, 
          minimum width=0.8cm, single arrow head extend=2mm] 
    at ($(json.east)!0.5!(tree.west |- json.east)$) {};
\end{tikzpicture}
    } 
    \caption{Path-tree for a JSON text. $H$ is the hash function. Each field of the JSON text is encoded as a node of the path-tree using \Cref{equation:treeConstruction} over the field’s key name. e.g., $p_1$ represents the path from the root to the field "id" as: $p_1=H(H(H(salt)||''identity'')||''id'')$.} 
    \label{Figure:pathTree}
\end{figure*}
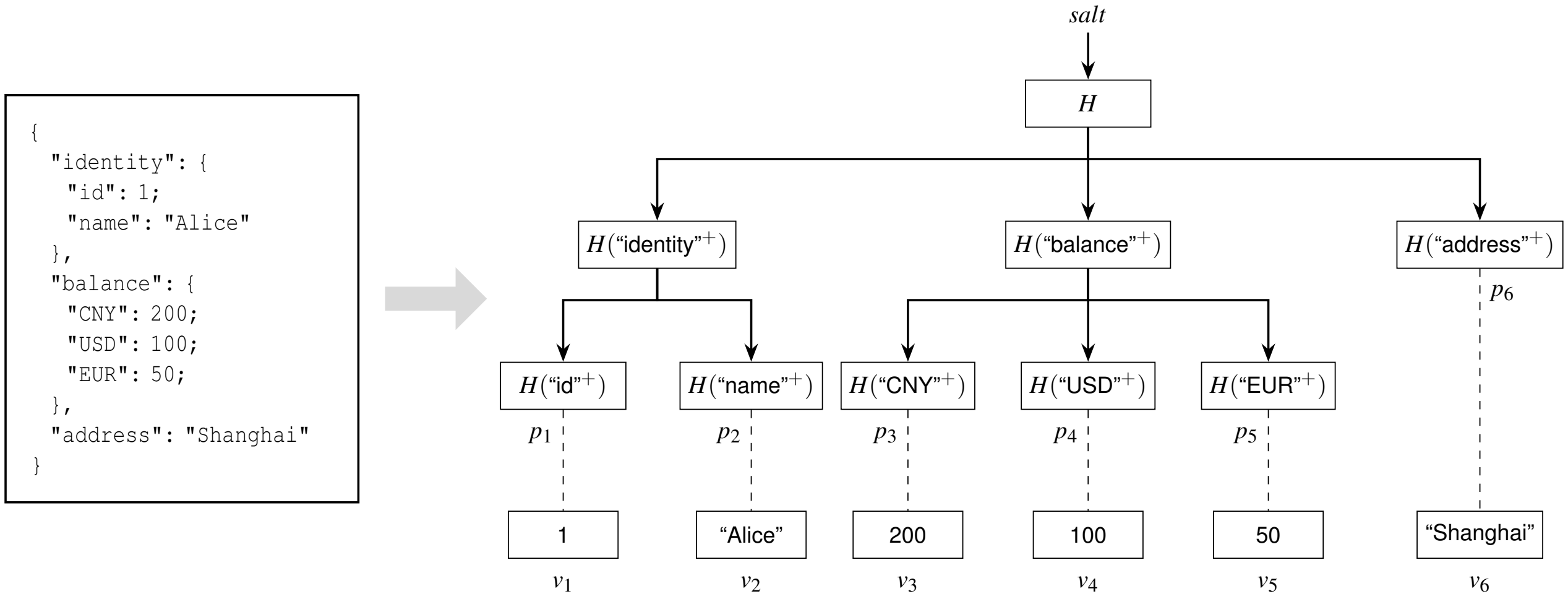

As shown in \cref{Figure:pathTree}, let $N\in\mathbb{Z}$ denote the number of values. $V$ denotes an array of all the values appear in the JSON text (e.g. $V[2]=\text{Alice}, V[6]=\text{Shanghai}$), $d_i$ denotes the nesting depth of $V[i]$. Excluding the primitive values, the keys within a JSON text are mapped to the nodes of a path-tree. For a attribute field with key $key$ and parent node $Node_{Parent}$, its node is computed as \begin{gather}
    Node_{child}=H(key^+)=H(Node_{Parent}||key)
    \label{equation:treeConstruction}
\end{gather} where $H$ denotes the hash function, the value of each node is computed as the cryptographic hash of the concatenation of the current $key$ and the value of its parent node. We define $path_i$ as the $i$-th element in the field array, which records the sequence of $key$ values from the root of the path-tree down to the $i$-th leaf node. Each $i$-th value in the JSON document is uniquely mapped to a specific leaf node in the path-tree, which denoted as $p_i$, can be used together with attribute value for subsequent selective disclosure. The root node of this tree is defined as a secret low entropy pseudo-random salt $salt$, which generated by an initialization vector that encapsulates essential metadata such as general document information and the validity period of the current session.

Regarding array structures within a JSON document, which may contain various key-value pairs or nested objects, their treatment during the path-tree construction is governed by the verifier's query model. If the verifier performs an index-based query, the indices must strictly preserve the original sequential order of the values as they appear in the JSON text. This rigid ordering guarantees that the generated path-tree for any given JSON document is entirely deterministic and structurally unique. Conversely, if the verifier relies on key-based queries rather than indices during the selective disclosure phase, the internal sequential ordering of the array elements can be ignored.

\subsection{Commitment Scheme}
\label{SD-JWCom}

In order to achieve constant commitment size and efficient both proof generation and verification, while maintaining a constant-size commitment, SD-JWCom is built on the Pedersen vector commitment scheme. This is motivated by the following considerations: (1) A Pedersen vector commitment scheme maps a set of messages to a single group element on an elliptic curve, which yields a constant size commitment that equal to the length of a group element (e.g., 32 bytes on the BN254 curve); (2) The commitment generation involves only scalar multiplications and group additions, incurring substantially lower computational overhead than pairing-based schemes, such as BBS+ signature; (3) The Pedersen commitment requires no trusted setup. Furthermore, we combine the commitment scheme with a Designated Verifier Proof protocol, binding the verification to the verifier public key, making the proof can be simulated by the verifier to generate a valid proof, therefore cannot use it to persuade a third party of the disclosed claims correctness.

Based on the hardness of the \textit{Discrete Logarithm Problem} (DLOG), we construct our selective disclosure commitment scheme by binding each attribute value of JSON file to its corresponding path value $p_i$ of the path-tree, and subsequently mapping these paths to group generators via a $\mathrm{MapToGroup}$ function.

Below, we present the scheme, assume that the verifier performs an index-based query:

$\bullet$ $\mathrm{Setup}(1^\lambda,n)\rightarrow pp, pp=(\mathbb{G},h,g_1,\cdots,g_n)$. Let $\mathbb{G}$ be a (multiplicative) group of prime order $q$, with randomly chosen generators $h$, Let $g_i\leftarrow \mathrm{MapToGroup}$ $(p_i)$.

$\bullet$ $\mathrm{Commit}(pp, v_1,\cdots,v_n)\rightarrow C$:

1. The prover $\mathcal{P}$ samples $z \overset{\$}{\leftarrow} \mathbb{F}_q$;

2. Compute commitment $C=h^z \prod_{i=1}^ng_i^{H(v_i)}$.

$\bullet$ $\mathrm{SelectOpen}(C,pp, I,\{v_j\}_{j\in I})\rightarrow \pi$: 

1. $\mathcal{V}$ chooses the set of index $ I$, and sends $k\leftarrow h^\tau$ to $\mathcal{P}$, where $\tau \overset{\$}{\leftarrow} \mathbb{F}_q$.

2. $\mathcal{P}$ samples $r,e_1,s\overset{\$}{\leftarrow} \mathbb{F}_q$ and $r_i\overset{\$}{\leftarrow} \mathbb{F}_q$ for $i\in U$ where $ U=[n]\setminus I$, and computes $\alpha_1\leftarrow h^r\prod_{i\in U}g_i^{r_i}$, $\alpha_2\leftarrow h^s\cdot k^{-e_1}$. Then packages the context as $\mathrm{ctx}=(pp,C,I,\{v_j\}_{j\in I},k)$ and sets $e= H(\mathrm{ctx}||\alpha_1||\alpha_2)$, compute $e_2=e-e_1\pmod q$ and $\beta\leftarrow r-ze_2\pmod q$, $\beta_i\leftarrow r_i-e_2H(v_i)\pmod q$ for $i\in U$, sends $(\pi,\{v_j\}_{j\in I})$ to $\mathcal{V}$ where $\pi=(\beta,s,e,e_1,\{\beta_i\}_{i\in U},\{path_{j}\}_{j\in I})$.

$\bullet$ $\mathrm{Verify}(C,pp, I,\{v_j\}_{j\in I},\pi)\rightarrow 0/1$: $\mathcal{V}$ first checks $g_j$ using the verification paths $path_j$ for these values, then recovers $e_2$, computes $$\alpha_1=h^\beta\prod_{i\in U}g_i^{\beta_i}\cdot \left(C\cdot ((\prod_{j\in I}g_j^{H(v_j)}))^{-1}\right)^{e_2}, \ \ \  \alpha_2\leftarrow h^s\cdot k^{-e_1}$$Then checks whether $e=H(\mathrm{ctx}||\alpha_1||\alpha_2)$. If all above check pass, $\mathcal{V}$ outputs 1; 0 otherwise.

\noindent \textbf{Remark 4.1.} It is worth noting that during the $\mathrm{Verify}$ phase, the verifier $\mathcal{V}$ is not required to compute or verify the generators $g_i$ associated with the undisclosed values ($i \notin  I$). The undisclosed values and its corresponding generators are cryptographically bound to the initial commitment $C$ and  blinded within the response $C_r$. This significantly reduces the verifier's computational overhead, strictly bounds the verification complexity to $O(m)$, where $| I|=m$.

\noindent \textbf{Remark 4.2.}(MapToGroup function): A deterministic map converts an arbitrary string (the of value $p_i$) into a finite group generator. Our construction adopts the Hash-to-Curve mapping (IETF RFC 9380) \cite{faz-hernandezHashingEllipticCurves2023}, which maps the results of hash function to a elliptic curve group like Secp256k1, BLS12-381 and curve25519.

\noindent \textbf{Remark 4.3.} 
To accommodate different practical scenarios, the verifier's random sampling of $\tau$ in the $\mathrm{SelectOpen}$ algorithm can be treated as an initialization phase for generating the verifier's public-private key pair $(pk,sk)$, i.e. $sk:=\tau, pk:=h^\tau$. This modification transforms the interactive verification process of SD-JWCom into a DVP, which guaranteeing proof non-transferability under a non-interactive protocol.\\

\subsection{Security Properties}
\label{sec:anylsis}

We next discuss the features of our construction.


\noindent \textbf{Binding.} For any PPT adversary $\mathcal{A}$, given public parameter $pp$, it is computationally infeasible to find $v_i'\neq v_i$ that generates the same commitment $C$.
\begin{proof}
Suppose an adversary $\mathcal{A}$ can generate the same commitment $C$ for two distinct values $v_j\neq v_j'$, which implies $C=W\cdot g_j^{H(v_j)}$ and $C=W'\cdot g_j^{H(v_j')}$, that yields $\frac{W}{W'}=g_j^{H(v_j')-H(v_j)}$ which leads to $g_j=(h^{z-z'}\cdot\prod_{i\neq j }g_i^{(\cdots)})^{\frac{1}{H(v_j')-H(v_j)}}$. If this equation holds, $g_j$ can be represented as a linear combination of the other generators. Namely, $\mathcal{A}$ has found $x_0, \dots, x_n$ such that $g_j = h^{x_0} \cdot g_1^{x_1} \cdot g_2^{x_2} \cdots$ holds. This contradicts the setup phase. 
\end{proof}

\noindent \textbf{Knowledge Soundness of Selective Opening.} The property ensures that for any PPT adversary $\mathcal{A}$ without knowing $z$, $\tau$ and undisclosed attributes $v_i$, the probability of generating a valid proof is negligible. 

\begin{proof}
    Suppose there exists an adversary $\mathcal{A}$ capable of forging a valid proof. We construct a polynomial-time knowledge extractor $\mathcal{E}$ with rewinding access to $\mathcal{A}$, which has the ability to access the hash function $H$ (which serves as a random oracle here).

    Define $Y=C\left(\prod_{j\in I}g_j^{H(v_j)}\right)^{-1}$. $\mathcal{E}$ rewinds $\mathcal{A}$ and accesses the random oracle $H$ to obtain two accepting transcripts sharing the same $\alpha_1,\alpha_2$ but having distinct hash response $e'$ that $e\ne e'$ as $T=(\alpha_1,\alpha_2,e,e_1,\beta,s,\{\beta_i\}_{i\in U})$ and $T'=(\alpha_1,\alpha_2,e',e_1',\beta',s',\{\beta_i'\}_{i\in U})$. It implies 
    \begin{gather}
    h^\beta\prod_{i\in U}g_i^{\beta_i}Y^{e_2}=h^{\beta'}\prod_{i\in U}g_i^{\beta_i'}Y^{e_2'} \label{equation:soundness1}
    \\
    h^s k^{-e_1}=h^{s'}k^{-e_1'} \label{equation:soundness2}
    \end{gather} which $e_2'=e'-e_1'\pmod q$, we distinguish two cases according to the values of $e_2$ and $e_2'$.

    Case 1: $e_2\ne e_2'$. From \cref{equation:soundness1}, we obtain $Y^{e_2'-e_2}=h^{\beta-\beta'}\prod_{i\in U}g_i^{\beta_i-\beta_i'}$. $\mathcal{E}$ computes $$z^*=\frac{(\beta-\beta')}{(e_2'-e_2)}\pmod q,\ \ \  x_i^*=\frac{(\beta_i-\beta_i')}{(e_2'-e_2)}\pmod q$$Therefore, $C=h^{z^*}\prod_{j\in I}g_j^{H(v_j)}\prod_{i\in U}g_i^{x_i^*}$. It implies that $\mathcal{E}$ can successfully extracts a valid witness $w^*=(z^*,\{x_i^*\}_{i\in U})$. By the binding property of SD-JWCom, the extracted exponents $x_i^*$ correspond to the hash values $H(v_i)$ of the undisclosed attributes, except with negligible probability.

    Case 2: $e_2= e_2'$. It yields $e_1\ne e_1'$, thus from \cref{equation:soundness2}, $\mathcal{E}$ computes $$\tau^*=\frac{(s-s')}{(e_1-e_1')}\pmod q$$which satisfies $k=h^{\tau^*}$. This implies obtaining two such accepting $T$ and $T'$ with non-negligible probability would break the DLOG assumption, given that $k$ is independently generated and its discrete logarithm is unknown to $\mathcal{A}$.

    The aforementioned analysis demonstrates that any successful adversary $\mathcal{A}$ must possess extractable knowledge of the secret values $\tau$, $z$ and the exponents $x_i^*$ correspond to the undisclosed attributes. Thus, the SD-JWCom scheme satisfies knowledge soundness property.
\end{proof}

\noindent \textbf{Zero-knowledge.} The proposed selective disclosure phase is Zero-Knowledge (ZK) in the \textit{Random Oracle Model}(ROM). We prove this via a simulator $\mathcal{S}$ which, given only $(pp, C,  I, \{v_j\}_{j\in I})$ and $k$, outputs a transcript perfectly indistinguishable from an honest protocol execution.
\begin{proof}
Suppose a simulator $\mathcal{S}$, that, without knowing the randomness $z$ and the undisclosed attribute values $v_i$, uniformly samples independent variables $\beta',s',e',e_1',\{\beta_i'\}_{i\in U}\overset{\$}{\leftarrow}\mathbb{F}_q$, sets $e_2'=e'-e_1'\pmod q$ and computes $Y=C\left(\prod_{i\in I}g_j^{H(v_i)}\right)^{-1}$, $\alpha_1'= h^{\beta'}\prod_{i\in U}g_i^{\beta_i'}Y^{e_2'}$ and $\alpha_2=h^s k^{-e_1}$. Then $\mathcal{S}$ programs the random oracle $H$ to output $e'$ for the given inputs as $H(\mathrm{ctx}||\alpha_1'||\alpha_2'):=e'$, thus the simulated proof $\pi_{sim}=(\beta',s',e',e_1',\{\beta_i'\}_{i\in U},\{path_j\}_{j\in I})$. 

In a real execution, $\mathcal{A}$ samples $e',e_1'\overset{\$}{\leftarrow}\mathbb{F}_q$, the joint probability distributions of the tuple $(e,e_1,e_2)$ and $(e',e_1',e_2')$ in both protocols are perfectly identical. In addition, for the real protocol, $r,\{r_i\}_{i\in U},e_1$ and $s$ are sampled randomly, which ensures that $\alpha_1$, $\alpha_2$, and $\beta$ are each uniformly distributed over their respective groups. Thus, the hash output $e=H(\mathrm{ctx}||\alpha_1||\alpha_2)$ is a uniformly distributed random value over $\mathbb{F}_q$. Consequently, the simulated proof $\pi_{sim}$ and the real proof $\pi$ share identical probability distributions. The verifier cannot distinguish these in polynomial-time. 

Additionally, The commitment and the transcript of selective disclosure phase leaks no information about the structure of any undisclosed data to an adversary. We provide the analysis in \cref{theo}. Combined with this, the protocol leaks absolutely no information regarding the randomness $z$, $\tau$ or the undisclosed attribute values, thereby satisfying the Zero-Knowledge property.
\end{proof}
\noindent \textbf{Proof Non-transferability}: In order to prove this property, we need to construct a polynomial-time simulator $\mathcal{S'}$ that can perfectly forge a valid protocol transcript without any interaction with the real prover $\mathcal{P}$ and without knowing the secret witness $(z, v_i|_{i \in  U})$.
\begin{proof}
Suppose a simulator $\mathcal{S'}$ that possesses the designated verifier's secret $\tau$ and the public statement as $\mathrm{ctx}=(pp,C,I,$ $\{v_j\}_{j\in I},k)$. It firstly computes $Y=C\left(\prod_{j\in I}g_j^{H(v_j)}\right)^{-1}$ and randomly samples the randomness $\beta',e_2',r',\{\beta_i'\}_{i\in U} \xleftarrow{\$} \mathbb{F}$ to compute the response component $\alpha_1=h^\beta\prod_{i\in U}g_i^{\beta_i}Y^{e_2}$, and back-calculates $\alpha_2'=h^u$. Then $\mathcal{S'}$ computes $e'\leftarrow H(\mathrm{ctx}||\alpha_1'||\alpha_2')$ and $e_1'=e'-e_2'\pmod q$. Then uses the designate verifier secret $\tau$ to generate $s'=(r'+\tau\cdot e_1) \pmod q$ to force the verification pass, the forged proof $\pi_{forge}=(\beta',s',e',e_1',\{\beta_i'\}_{i\in U},\{path_j\}_{j\in I})$. 

By the construction, $\alpha_1'$ and $\alpha_2'$ satisfies the verification equations, $e_2'=e'-e_1'\pmod q$ and $e'=H(\mathrm{ctx}||\alpha_1'||\alpha_2')$, the simulated proof $\pi_{forge}$ can be accept successfully.

Same as the analysis of zero-knowledge property. In an honest execution, the prover samples $r,e_1,s,\{r_i\}_{i\in U}$ uniformly from $\mathbb{F}_q$ and computes $\beta,\{\beta_i\}_{i\in U}$. Thus, the joint probability distributions of the simulated transcript $(e',e_1',s')$ and $(\alpha_1',\alpha_2')$ are completely identical and perfectly indistinguishable. That means any entity who has $\tau$ can independently generate a valid transcript using these public parameters, which renders the transcript incapable of convincing any uninvolved third party, ensures that the scheme satisfies proof non-transferability.
\end{proof}

\subsection{Computation Cost}
We present the computation cost for the \textbf{SD-JWCom} scheme. For simplicity, Let $N$ denotes the total number of JSON values; $m$ and $d$ denote the number of selective disclosed claims and the maximum JSON nesting depth respectively. We adopt the Hash-to-Curve mapping to generate $g_1,\cdots,g_n$ and quantify the computational cost primarily in terms of scalar multiplications ($\text{MUL}$), as these are the dominant operations compared to group additions ($\text{ADD}$).

\noindent \underline{$\mathrm{Commit}$}: The primary computation cost of the commitment generation lies in the execution of $N+1$ multiplications. Consequently, the computational complexity is linear with respect to the number of values as $O(N)$; 

\noindent \underline{$\mathrm{SelectiveOpen}$}: $\mathcal{P}$ compute two elliptic curve points $\alpha_1$ and $\alpha_2$ requiring $(N-m+3)\cdot\mathrm{MUL}$ and $(N-m+1)\cdot \mathrm{ADD}$. Additionally it performs $(N-m+1)$ scalar multiplications and subtractions over $\mathbb{F}_q$ to generate $\beta$ and $\{\beta_i\}_{i\in U}$. Assuming that the attribute hashes are precomputed in the phase of Commit, the prover performs one Fiat–Shamir hash evaluation. Consequently, the computational complexity of selective opening is $O(N-m+1)$. 

\noindent \underline{$\mathrm{Verify}$}: Verifying each generator entails $O(d)$ hash computations and MapToGroup operations. The computation cost of verification equation $\alpha_1$ and $\alpha_2$ involves a set of group operations and hash computations that scales linearly with the total number of values $N$, primarily consisting of $(N+4)\cdot\mathrm{MUL}$ and $(N+2)\cdot \mathrm{ADD}$. Alternatively, the elliptic curve computations can be optimized using $(N+2)$ \textit{Multi-Scalar Multiplication} (MSM) and one double-scalar multiplication, together with $m$ additional field multiplications.

\noindent \underline{\textit{Proof size}}: The proof transcript $\pi$ consists of $(N-m+4)$ group elements and corresponding verification path: $\pi=(\beta,s,e,e_1,\{\beta_i\}_{i\in U},\{path_j\}_{j\in I})$. The size of the proof is linear with $m$ and the depth of $path_j$. Additionally, the disclosed attribute values are transmitted alongside the proof. Hence, the total communication size is $|\pi|+\sum_{j\in I}|v_j|$.

\noindent \textbf{Remark 4.4.} Since the execution time of hash functions is typically more than three orders of magnitude lower than that of scalar multiplications, the primary computational bottleneck in both the commitment and verification phases remains the scalar multiplication operations.

\section{JSON-Oriented Digital Credentials (JDC)}
In this section, we will introduce the JDC protocol, the application of SD-JWCom for credential protocol, inherits the properties of SD-JWCom and allow the user to decide by themselves which claims to protect. 

\subsection{Overview}


The JDC protocol is constructed on the HTTPs request-response architecture, and leverages extended HTTP header fields to carry data credentials and related parameters, which ensuring architectural compatibility with the deployed Internet infrastructure.

Throughout this protocol, we consider the following three parties: (1). The Server/Issuer: provides the raw JSON text, verifies the commitment and signs the response content to generate credential; (2). The Client/Holder: generates commitment for the JSON text and stores the signature provided by the Server, upon receiving a request from a third-party verifier to disclose the specific data values, produces the corresponding selective disclosure proofs; (3). The Verifier (typically third party or blockchain): retrieves the Server’s public key from a specific endpoint to verify the validity of the signature and the correctness of the selective disclosure proofs. 

To achieve both data integrity and Proof Non-transferability, we partition the credential lifecycle into two distinct phases: Authority Issuance and Privacy-Preserving Presentation. In the first phase, the Issuer signs the JSON commitment to ensure data origin authenticity. During the presentation phase, the holder and verifier execute the selective disclosure protocol. Built on SD-JWCom, the JDC protocol naturally inherits proof non-transferability, effectively prevents the verifier from maliciously spreading the holder's private information.

\begin{figure}[htbp]
    \centering
    \resizebox{\columnwidth}{!}{
        \begin{tikzpicture}[
    font=\sffamily,
    block/.style={
        draw, line width=1.2pt, rectangle, rounded corners=8pt,
        minimum width=1.8cm, minimum height=1cm, align=center
    },
    arrow/.style={->, >=Latex, line width=1.2pt},
    lbl/.style={align=center, font=\sffamily\small, inner sep=2pt}
]

\node[block] (server) {Server\\/Issuer};
\node[block, right=2.8cm of server] (client) {Client\\/Holder};
\node[block, right=2.8cm of client] (verifier) {Verifier};

\def\yshift{0.12cm} 

\draw[arrow] ($(client.west) + (0, \yshift)$) -- ($(server.east) + (0, \yshift)$)
    node[midway, above, lbl] {1. Commitment};
\draw[arrow] ($(server.east) - (0, \yshift)$) -- ($(client.west) - (0, \yshift)$)
    node[midway, below, lbl] {2. Signature};

\draw[arrow] ($(verifier.west) + (0, \yshift)$) -- ($(client.east) + (0, \yshift)$)
    node[midway, above, lbl] {3. SelectiveOpen\\Request};
\draw[arrow] ($(client.east) - (0, \yshift)$) -- ($(verifier.west) - (0, \yshift)$)
    node[midway, below, lbl] {4. Signature+Proof};

\end{tikzpicture} 
    }
    \caption{Overview of JDC scheme. First, commitment computation (by Client), second credential generation (by Server), third selective disclosure proof verification (by Verifier).}
\end{figure}
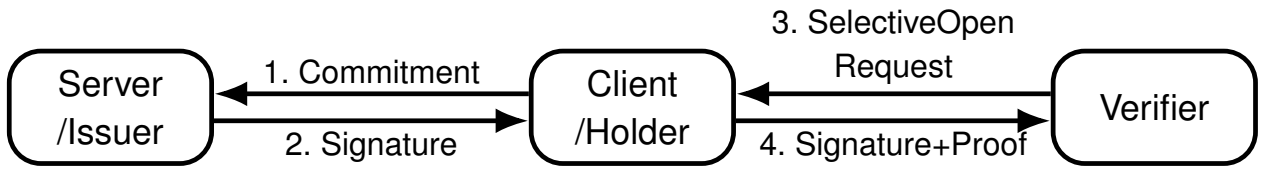

\subsection{Trust Infrastructure and Credential Issuance}

We adopt JOSE (JSON Object Signing and Encryption) framework for trust management. The issuance service is deployed based on the RFC 9421 (HTTP Message Signatures) standard, with content negotiations included in the header of the HTTP request, and credential transmission completed in the header of the HTTP response using RFC 9421. To ensure the integrity of commitments, the Server signs the JWS payload using a private key represented as a JWK, and then integrated into the HTTP response headers. Due to the paper page limitation, the formal RFC 9421 protocol are present in \cref{def2}. 

\noindent \textbf{JWK-based Key Management and Discovery}: Driven by considerations of practical deployability and interoperability, we employ JWK for public key distribution. Through the \textit{kid} mechanism, JWK establishes an explicit mapping between the signature and the corresponding public key. It bypasses the complex verification logic of certificate chains and ensures native support from standard web security frameworks, substantially reducing the deployment overhead.

\noindent \underline{\textit{Key Generation}}: The Server's public signing keys (e.g., ECDSA P-256) are stored in the JWK format. A JWK object shall contain the public key parameters along with a unique identifier, designated as \textit{kid} (Key ID), for the purpose of identifying the key.

\noindent \underline{\textit{Key Distribution}}: To enable verifiers to obtain public keys automatically, the Server publishes a set of JWK public keys at a predefined endpoint (typically /.well-known/jwks.json). During the verification of JDC's selective disclosure proof and signature, the verifier extracts the \textit{kid} parameter from the header to retrieve the matching public key from the published set, without manual installation of certificate files.

\noindent \textbf{JWS-based Signature Construction:} Upon receiving and verifying the JSON commitment $C$, the Server executes the JWS specification signing procedure in the following steps: 

(1). Construct the JWS Protected Header specifying the underlying signature algorithms (e.g., ES256k) and the \textit{kid} reference to the corresponding JWK.
    
(2). Encapsulates the commitment $C$ and parameter $pp$ to be signed into the JWS Payload.

(3). Construct the signature input by applying Base64URL encoding to both the header and the payload, then generate the signature $\sigma$ using the algorithm indicated in the header (such as SHA256) and the private key associated with the supplied \textit{kid}.

\noindent \textbf{Header Fields Definition:} To ensure the security of transmission, the JDC protocol extends standard HTTP response headers. The specific field definitions are outlined as follows:

$\bullet$ \textit{Want-JDC} (Request): A negotiation header used by the Client to request credential issuance, specifying the acceptable cryptographic commitment scheme, randomness and signature algorithms.

$\bullet$ \textit{JDC-Commit} (Response): Conveys the commitment $C$ and randomness $\rho$, which corresponding to the response JSON payload and blinding factor $z$, with the algorithm used to compute the commitment, the initialization public parameters $pp$.

$\bullet$ \textit{JDC} (Response): Carries the cryptographic commitment $C$, the Server's digital signature $\sigma_C$ generated over $C$, and essential verification metadata including the signature algorithm \textit{alg} and the public key identifier (\textit{kid}), formatted as a standard JSON Web Signature (JWS) object.

\noindent \textbf{Interaction Procedure for JDC Issuance:} The computation of the JSON commitment is performed by the Client, the randomness required for the commitment computation is generated by the Client and signed by the Server to prevent tampering. The interactive protocol defined as follows:

1. The Client initiates a standard HTTP request, embedding negotiation parameters within the \textit{Want-JDC} extension header. If the Server lacks support for this credential scheme, it will ignore this custom header and processes the request following the standard workflow.

2. Upon detecting negotiation header, the Server sends the requested JSON file to the Client over the TLS-secured channel established during the handshake. 

3. The Client parses the JSON text and samples $z \overset{\$}{\leftarrow} \mathbb{F}$, then computes $\rho\leftarrow h^z$ and generates the commitment value $C$, returns a composite response, wherein the corresponding fields are appended to the \textit{JDC-Commit} header. 

4. The Server recompute the commitment $C'$ with $\rho$, if $C'=C$, the Server signs it with $sk_{Server}$ and sends it to the Client as a digital credential by employing RFC 9421 (HTTP Message Signatures) to defend against man-in-the-middle tampering and replay attacks during transmission.

\begin{figure}[h]
  \includegraphics[width=\linewidth]{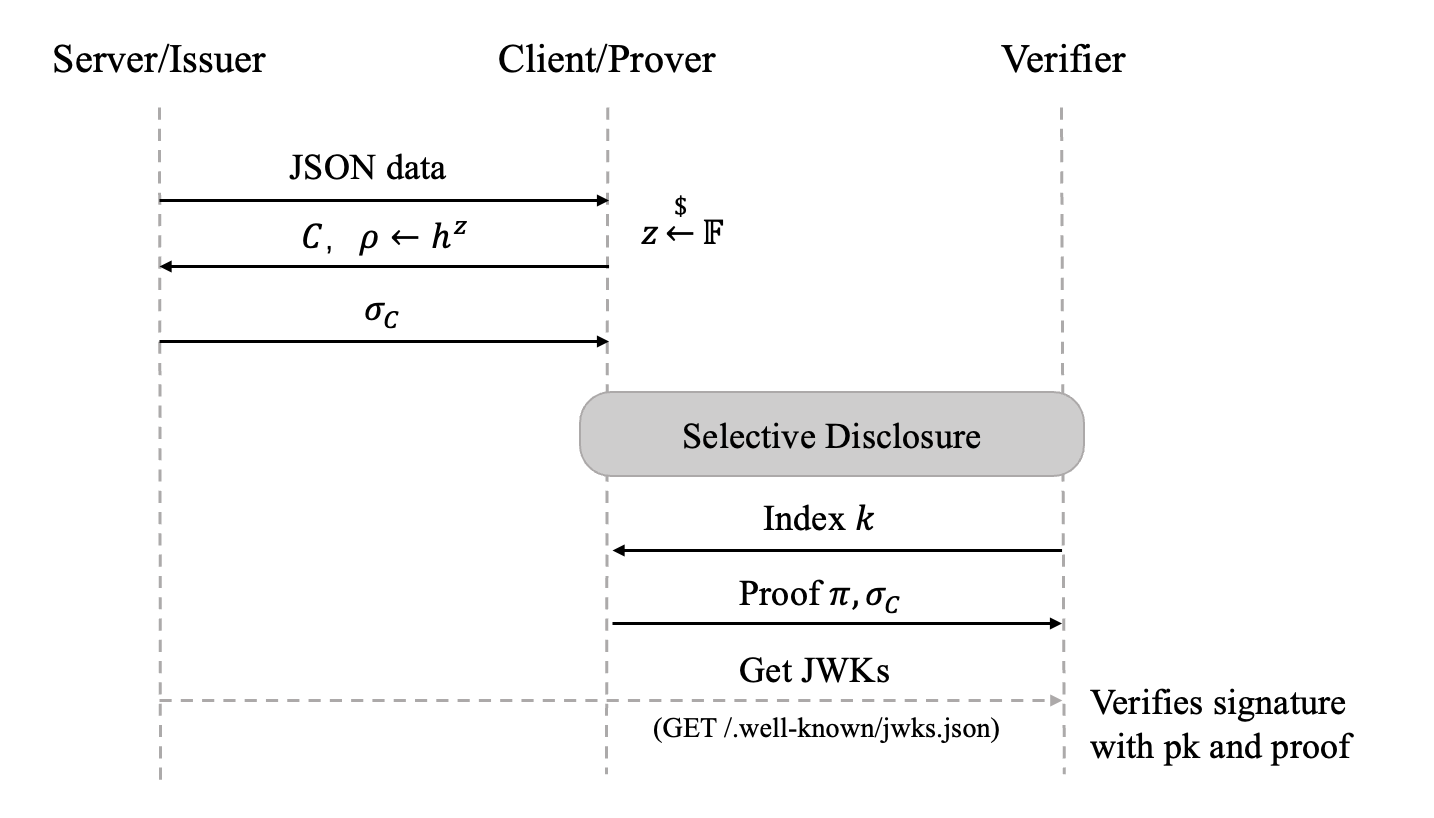}
  \caption{Interactive workflow of Server, Client and Verifier.}
  \label{figure3.}
\end{figure}

5. Finally, the Client verifies the RFC 9421 signature and extracts the encapsulated JWS object from the \textit{JDC} extension header, then stores it as the credential which is subsequently used to perform selective disclosure interactions with the verifier. The complete interaction workflow is presented in \Cref{figure3.}. 

\subsection{Selective Disclosure}

Driven by application requirements, the Client/holder can selectively disclose specific claims to a verifier while preserving the confidentiality of the remaining JSON values. Consistent with the issuance phase, to prevent malicious verifiers from stealing credentials and proofs to impersonate legitimate holders, the interaction process between the Client and the verifier remains based on RFC 9421.

\noindent \textbf{Credential Proof Generation}

\noindent Based on the selective disclosure indices $ I$ supplied by the verifier, the prover (credential holder) extracts the targeted claim value set $\{v_j\}_{j\in I}$ from the leaf nodes of the JSON Abstract Syntax Tree (AST), executes the algorithm $\mathrm{Select}$$\mathrm{Open}$ specified in \cref{SD-JWCom}, the prover encapsulates the commitment $C$ and the proof $\pi$ as well as disclosed claims into a JWC object, which defined in ~\cref{sec:serialization}, then package it together with the JWS received from the Server and sends to the Verifier.

\noindent \textbf{Credential and Proof Verification}

\noindent The verifier first parses the received JWS and JWC, queries the Server's standardized endpoint to fetch the set of public keys, retrieves the specific public key $pk$ indexed by the key identifier \textit{kid}, then validates the signature $\sigma_C$ with $pk$. Since the signature is generated over the JSON commitment $C$, ensures that $C$ originated from the claimed Server. Upon successful signature validation, the verifier verifies the correctness of the disclosure proof $\pi$. 

\noindent \textbf{Remark 5.2.} To achieve session unlinkability within the  present scheme, the following modifications may be incorporated:

1. The Client samples $\Delta z\xleftarrow{\$} \mathbb{F}$ and computes $\widetilde{C}\leftarrow C\cdot h^{\Delta z}$, then generates the zero-knowledge proof that: 1) signature $\sigma_C$ verifies successfully by public key indexed by \textit{kid}; 2) $\widetilde{C}$ is evaluated by $C$ and $\Delta z$. i.e.  $\pi_\sigma=\mathrm{ZK-PoK}\{pk_{kid}:\mathrm{Verify}(\sigma_C,C,pk_{kid})=1\land\widetilde{C}=C\cdot h^{\Delta z}\}$. Then sends $\pi_{\sigma}$ to the verifier.

2. Following successful verification of the zero-knowledge proof, the subsequent execution of the $\mathrm{SelectOpen}$ algorithm is performed exclusively over the new commitment $\widetilde{C}$. This guarantees that each credential presentation remains entirely randomized and unique, thereby providing unlinkability.

\subsection{Properties Analysis}

We prove that the JDC protocol achieves properties as following. Due to the page limitation, The formal proofs given \Cref{sec:JDCSecurity} of our paper.

\begin{theorem}
\label{thm:unforge}
  Given that SD-JWCom.$\mathrm{Commit}$ satisfies binding, and JWS is EUF-CMA secure, and $H(\cdot)$ is a collision-resistant hash function, the JDC protocol achieves unforgeability.
\end{theorem}
\begin{theorem}
\label{thm:zk}
  Given that SD-JWCom.$\mathrm{SelectiveOpen}$ satisfies hiding, and $H(\cdot)$ is a collision-resistant hash function, the JDC achieves Zero-knowledge.
\end{theorem}
\begin{theorem}
\label{thm:nontransfer}
  Given that SD-JWCom.$\mathrm{SelectiveOpen}$ satisfies zero-knowledge property, and the hardness of the Discrete Logarithm Problem (DLOG) in group $\mathbb{G}$, the JDC protocol achieves Non-transferability for proof and credential ownership. 
\end{theorem}
\begin{theorem}
\label{thm:replay}
  Given that HTTP Message signature (RFC9421) is EUF-CMA secure, and the hardness of the Discrete Logarithm Problem (DLOG) in group $\mathbb{G}$, the JDC protocol can resist the replay attack.
\end{theorem}

\section{Application Scenarios and Practical Implications}
\label{sec:Application}
To demonstrate practical utility, we analyze the applicability of SD-JWCom and the JDC protocol in two scenarios: the European Digital Identity (EUDI) Wallet framework and the autonomous Agent-to-Agent (A2A) networks, discuss how selective disclosure and proof non-transferability address their specific privacy and security requirements.\\
\noindent \textbf{In European Digital Identity (EUDI) Wallet.} The JDC protocol strictly conforms to the core specifications of the EUDI Wallet and the eIDAS 2.0 framework \cite{EIDAS20GengXinNeiRongHeGuiYaoQiuYuPeiXunXinXi}. Built upon a JSON-based commitment scheme and extended via the JSON Web Token (JWT) standard, the JDC protocol natively integrates with contemporary Web infrastructures and API ecosystems. Furthermore, the underlying SD-JWCom scheme achieves selective disclosure property, which satisfies the eIDAS 2.0 data minimization principle, allowing users to prove identity attributes without leaking personally sensitive information.

While satisfying the fundamental privacy requirements of EUDI, the JDC protocol also achieves non-transferability and replay-attack resistance for selective disclosure proofs. Existing EUDI implementations typically combine SD-JWT and Key Binding (KB) JWT to prevent intercepted credentials from being reused. This requires the holder to sign a KB-JWT payload containing the verifier's identity (e.g. \textit{client\_id}) and a nonce, which naturally increases the size of the credential. Additionally, EUDI relies on legal regulations and audit policies to mitigate the risk of data leakage by malicious verifiers. In contrast, the JDC protocol addresses these challenges by relying on underlying cryptographic hard problems, while also achieving a smaller credential size. For EUDI applications, our scheme eliminates the risks of credential trading and identity theft, ensuring that users' attributes cannot be impersonated, or even maliciously reused.

In terms of practical deployment, the selective disclosure proof of SD-JWCom is $O(m)$, and the time of proof generation and verification requires only $O(m)$ elliptic curve group operations and hash computations, which makes SD-JWCom well-suited for the rigorous bandwidth limitations and resource-constrained mobile devices for EUDI wallet applications.

\noindent \textbf{In Agent-to-Agent (A2A) Networks.} The A2A protocol is designed to seamlessly integrate into existing enterprise security and operational environments, it builds upon HTTPS and leverages OAuth/OpenAPI frameworks for authentication. The JDC protocol natively compatible with current A2A protocol standards, enables direct interoperability and information transfer among cross-domain and heterogeneous agents without modifying underlying existing A2A architectures. 


During the agent discovery phase, Agent Cards may expose core capabilities and underlying authentication metadata. It is necessary to dynamically mask non-essential information according to the invoker's authorization level. In the phase of task authorization and execution, the A2A protocol enforces the principle of data minimization to ensure that agents share only the minimal dataset requisite for task execution. When deployed in sensitive application areas such as healthcare, the user delegate access to their raw personal data to multi-agent systems, it must be protected during cross-domain collaborations \cite{rayReviewAgenttoAgentProtocol}. Equipped with selective disclosure capabilities, the SD-JWCom scheme protects the sensitive details in JSON messages, while Non-transferability prevents agents from misusing datapart information or impersonating identities. Additionally, SD-JWCom enables help agents to diagnose performance issues and provide comprehensive traceability for compliance investigations.

In large-scale scenarios, thousands of concurrent server-sent events streams and JSON-RPC calls may overload simple HTTP servers and exhaust TLS handshake resources. SD-JWCom has smaller proof sizes and proof generation times during the presentation and selective disclosure phase, can effectively mitigates packet fragmentation and frequent packet loss, decreases transmission latency to ensure seamless real-time interactions among multiple agents, enables the A2A system to operate efficiently under limited underlying resources at a lower storage cost.

\section{Implementation and Evaluation}  

\subsection{Implementation}

We implemented SD-JWCom in Rust ($\approx$ 800 lines of code) together with an application for the JDC credential protocol ($\approx$ 1500 lines of code). To ensure a standardized Linux environment, all experiments were conducted in an Ubuntu 20.04.3 LTS virtual machine (kernel 5.13.0) allocated 4 CPU cores. The virtual machine was hosted on an Apple Silicon M1 CPU @ 3.2 GHz with 8GB of RAM. Each of reported figures and tables is the average of 100 independent executions. 

The hash function for path-tree construction is SHA-256. The security parameter for the commitment scheme is set to $\lambda$=128 bits. The number of key-value pairs in the JSON text ranges from 0 to 200, and the depth ranges from 2 to 10. We follow the standard \textbf{Hash-to-Curve} framework specified in RFC 9380 to produce generators with unknown discrete logarithms, adopt the Ristretto255 \cite{hamburgDecafEliminatingCofactors2015} implementation of Curve25519 provided by the \textit{curve25519-dalek} library, which internally realizes this standard efficiently and securely via the \textit{Elligator 2} mapping. This choice preserves the real-world adoption of Curve25519 while meeting the security requirements of a prime-order group. In the following, we present our experimental results and analysis, while the details of the JDC protocol are provided in \cref{eval}.

\subsection{Evaluation for SD-JWCom}

\begin{figure*}[ht!]
    \centering 
    \begin{subfigure}[b]{0.45\textwidth}
        \centering
        \includegraphics[width=\linewidth]{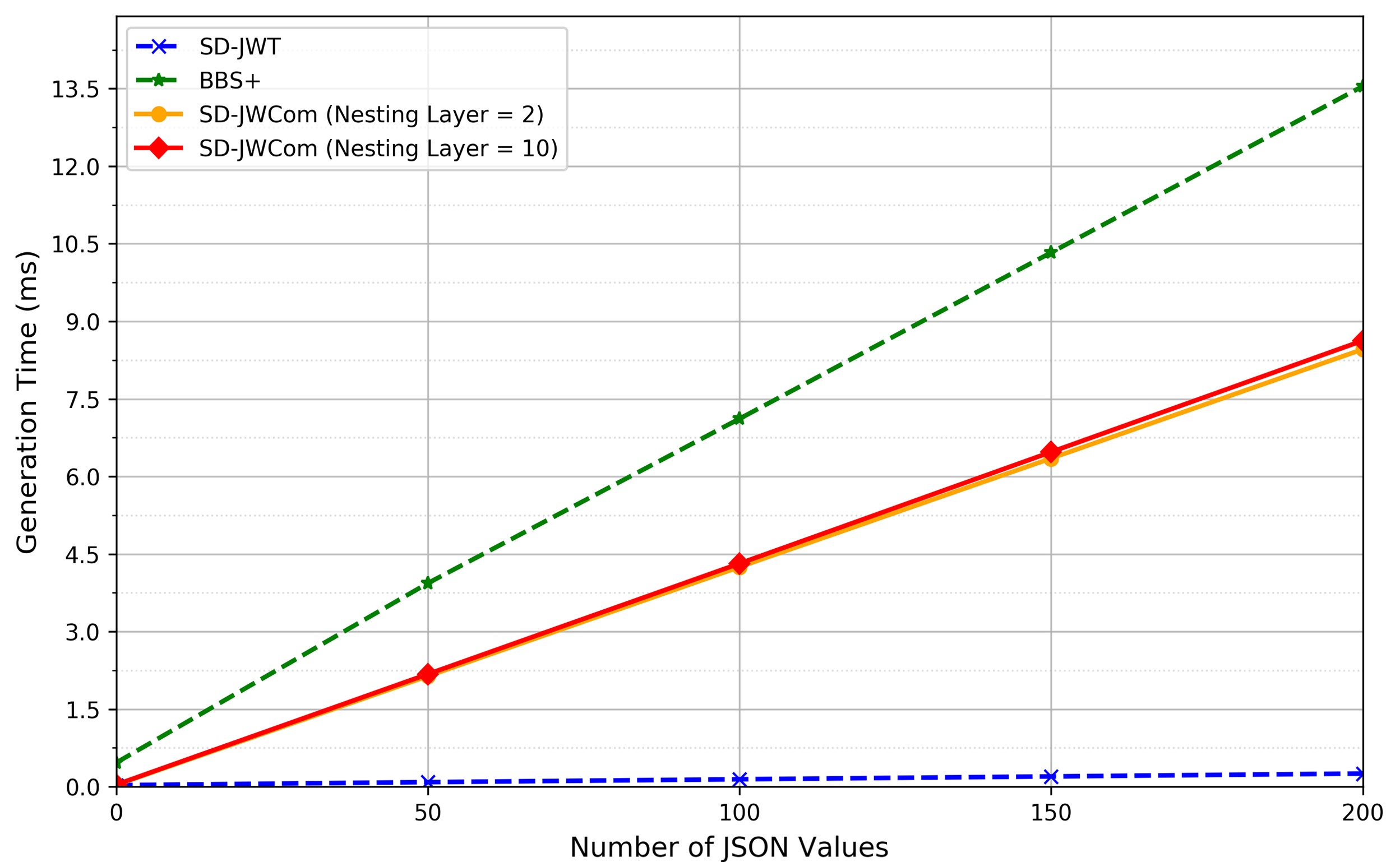}
        \caption{Commitment Generation/Issuance time for JSON text with different number of values.}
        \label{Figure:subA}
    \end{subfigure}
    \hspace{0.3cm}
    \begin{subfigure}[b]{0.45\textwidth}
        \centering
        \includegraphics[width=\linewidth]{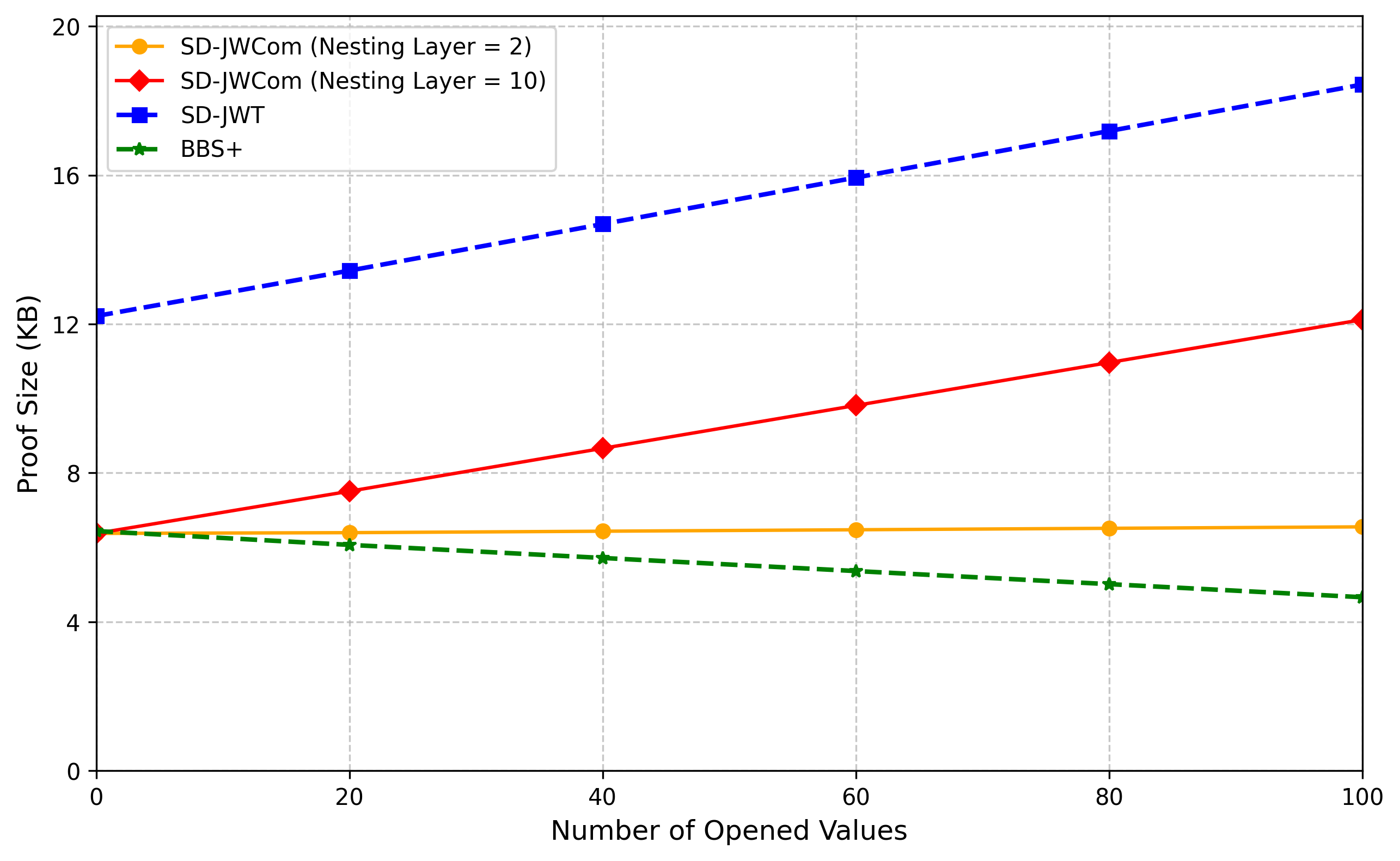}
        \caption{Proof size for varying numbers of disclosed claims of a JSON file with 200 values.}
        \label{Figure:subB}
    \end{subfigure}
    
    \vspace{0.5cm}
    
    \begin{subfigure}[b]{0.45\textwidth}
        \centering
        \includegraphics[width=\linewidth]{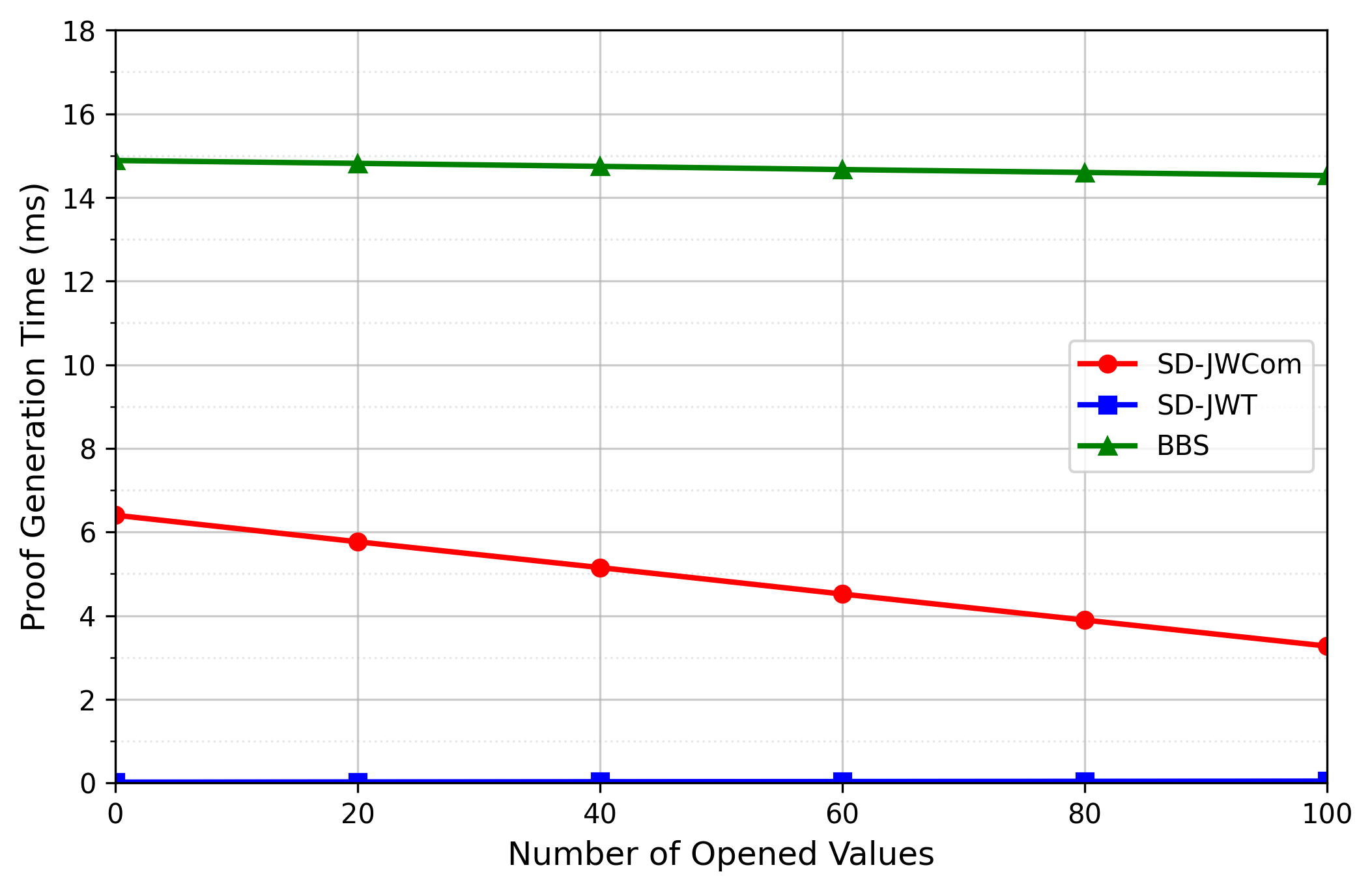}
        \caption{Proof generation time for varying numbers of disclosed claims of a JSON file with 200 values.}
        \label{Figure:subC}
    \end{subfigure}
    \hspace{0.3cm}
    \begin{subfigure}[b]{0.45\textwidth}
        \centering
        \includegraphics[width=\linewidth]{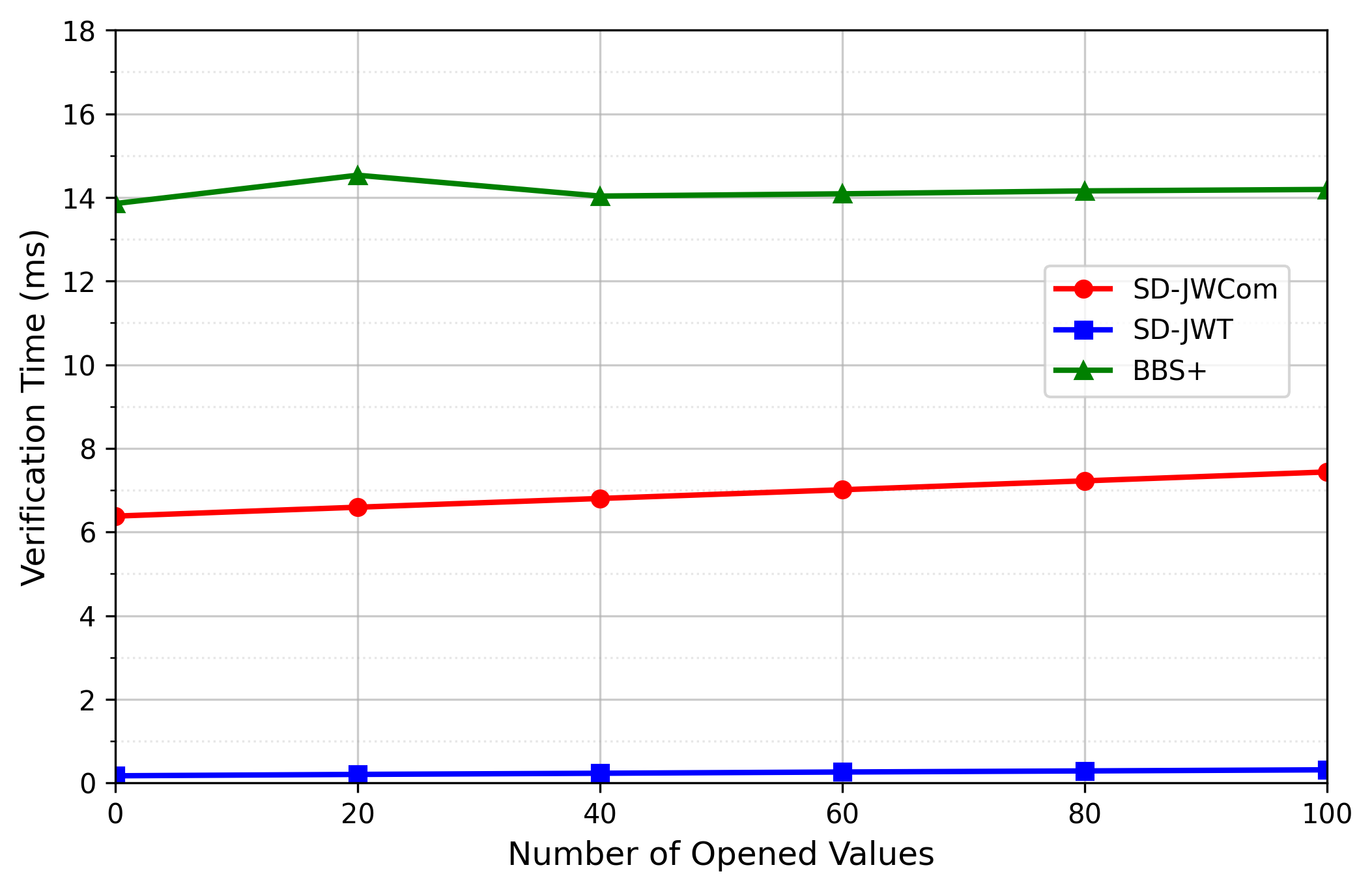}
        \caption{Verification time of selective disclosure for a JSON with 200 values.}
        \label{Figure:subD}
    \end{subfigure}
    \caption{Performance evaluation of our scheme for different structured JSON text.}
    \label{Figure:performance}
\end{figure*}

To evaluate the efficiency of our scheme, we conducted experiments across JSON files with varying structural nesting depths, total number of values, and number of selectively disclosed claims. We benchmarked our approach against SD-JWT \cite{OpenwalletfoundationlabsSdjwtrust2025} and BBS+ \cite{MattrglobalPairing_crypto2026,buldiniBenchmarkingSelectiveDisclosure2025}. The experimental results are illustrated in \Cref{Figure:performance}. Specifically, the commitment generation time consists of the Abstract Syntax Tree (AST) parsing of the JSON file, path-tree construction, public parameter initialization, and the commitment computation. The proof comprises the parameters necessary for commitment verification and the path strings required to verify the generators.

As illustrated in \Cref{Figure:performance}, the proof generation of SD-JWCom exhibit an asymptotic complexity of $O(m)$, where $m$ denotes the number of disclosed claims, the proof size is $O(m\cdot d)$ for $d$ represents the maximum JSON nesting depth. During commitment generation and proof verification, the depth $d$ affects only the number of hash function invocations, resulting in a timing difference on the order of microseconds, which makes the depth parameter act as a negligible constant to which illustrated in \Cref{Figure:subA,Figure:subD}. Consequently, our construction demonstrates significant performance advantages for flat JSON structures (characterized by shallow nesting depths and a large volume of claims) which are widely observed in most practical applications.

\noindent \textbf{Presentation size.} We evaluate the presentation sizes of different schemes for a JSON file containing 200 attributes, varying the number of disclosed attributes from 0 to 100. The results show that the proof size of SD-JWCom depends on both the number of undisclosed attribute responses and the lengths of the disclosed paths. At a nesting depth of 2, the proof size increases from 6.53 KB to 6.71 KB; at a nesting depth of 10, it increases from 6.53 KB to 12.40 KB due to the additional path verification overhead. Meanwhile, the proof size of BBS+ decreases linearly from 6.59 KB to 4.77 KB, whereas the SD-JWT presentation size increases from 12.50 KB to 18.87 KB. These demonstrate that SD-JWCom maintains a relatively small and stable proof size for shallow JSON files, for the JSON has complex nested structure, verification paths become the dominant source of communication overhead in deeply nested structures. Nevertheless, even at a nesting depth of 10, its proof size remains low-to-moderate between those of BBS+ and SD-JWT. 

\noindent \textbf{Latency.} For a JSON credential containing 200 values, the commitment generation time of SD-JWCom averages 8.55 ms, whereas SD‑JWT issuance takes less than 1 ms and BBS+ requires approximately 15.5 ms. When the number of disclosed attributes increases from 0 to 100, The proof generation time of SD-JWT remains essentially constant, varying only between 0.021 ms and 0.043 ms, whereas that of BBS+ signatures is stable within the range of 14.598$-$14.954 ms. In contrast, SD-JWCom exhibits a reduction in proof generation time from 7.474 ms to 4.082 ms; Additionally, we measured proof verification: the time for SD-JWT grows from 0.22 ms to 0.38 ms, while that for BBS+ signatures ranges from 14.32 ms to 14.80 ms. In contrast, SD-JWCom requires 6.73 ms to 7.69 ms, corresponding to a verification speedup of approximately 1.92$\times$ to 2.22$\times$ over BBS+ signature. 

This experimental results indicate that SD-JWCom does not dominate in every single dimension, but instead achieves a favorable trade-off among proof size and computation cost. It exhibits moderate proof size and low-to-moderate computational overhead, and scales more gracefully when both the number of disclosed claims and nesting depth increase, well‑satisfied to meet practical deployment requirements.




\section{Conclusion}

This paper presents SD-JWCom, an efficient concrete JSON web commitment scheme which satisfies non-transferability for selective disclosure. Compared with SD-JWT and BBS+ signature, SD-JWCom achieves an better trade-off between computational efficiency and proof size. As an application of SD-JWCom, we implement it within the procedures of credential issuance and selective disclosure. To ensure compatibility with the existing web ecosystem, the protocol interactions HTTP standard and RFC 9421, without any modification of underlying infrastructure.







\appendix

\section*{Ethical Considerations}

Our research focuses on efficiently and securely achieving selective disclosure for JSON file. We strictly adhere to ethical guidelines, avoiding deceptive practices, unauthorized disclosures, live system experiments, or any actions that could compromise the well-being of our team. Consequently, our work aims to achieve selective disclosure with a favorable trade-off among proof size and computation cost, while satisfying non-transferability.

\section*{Open Science}
We provide an anonymous artifact at: \url{https://anonymous.4open.science/r/SD-JWCom-0C75/}. The artifact includes: (1). the implementation of SD-JWCom, including JSON data parsing, JSON path-tree construction, commitment computation, selective opening, and proof verification; (2). the implementation of the JDC protocol, covering the full client‑server interaction flow; (3). benchmark data; (4). figures presenting the experimental results; (5). documentation that describes reproduction steps.

\section{Signature Scheme}

\noindent \textbf{Definition A.1} A signature scheme (for message space $\mathcal{M}$) consists of three PPT algorithms $(\mathrm{KeyGen},\mathrm{Sign},\mathrm{Verify})$ such that:
\begin{itemize}
    \item $\mathrm{KeyGen}(1^\lambda)\rightarrow (pk,sk)$: outputs a public key $pk$ and a secret key $sk$.
    \item $\mathrm{Sign}(m,sk)\rightarrow \sigma$: takes the secret key $sk$ and a message $m\in\mathcal{M}$ and outputs a signature $\sigma$.
    \item $\mathrm{Verify}(pk,m,\sigma)\rightarrow 0/1$: takes the public key $pk$, message $m$ and signature $\sigma$ as input, and outputs 1 when the signature is valid; 0 otherwise.
\end{itemize}

\section{Background}

\subsection{JSON Signing and Encryption (JOSE)}
\label{def1}

The JOSE consists of four standard frameworks as following: 

$\bullet$ JWS: Encapsulates and authenticates data by applying digital signatures or \textit{Message Authentication Codes} (MACs) to JSON payloads, utilizing Base64URL encoding for safe serialization. A JWS includes JOSE Header, JWS Payload and JWS Signature.

The signing input and the signature $\sigma$ are computed as:
\begin{gather*}
SignInput = SHA256(\mathrm{Base64Url}(header) \parallel \mathrm{'.'} \parallel \\\mathrm{Base64Url}(payload)),\\
\sigma = \text{Sign}_{\mathrm{alg}}(SignInput, sk)
\end{gather*}

$\bullet$ JWK: A JSON data structure that represents a cryptographic key, The members of the object represent properties of the key, including its value, such as "\textit{alg}", "\textit{use}" and "\textit{kid}".

$\bullet$ JWE: Represents the encrypted content using JSON data structures. A JWE includes JOSE Header, JWE Encrypted Key, JWE Initialization Vector, JWE Ciphertext and JWE Authentication Tag.

$\bullet$ JWA: Formalizes the cryptographic algorithms and their standardized identifiers utilized across the JWS, JWE, and JWK specifications. Furthermore, it details the specific semantics and operations associated with these algorithms and key types.

The JOSE framework extends the \textit{Certificate Authority} (CA) trust chain directly to the application layer. In practice, JWS and JWK jointly establish a complete authentication paradigm. Driven by the widespread adoption of the OAuth 2.0 framework and the OIDC protocol, the JOSE suite has evolved into the most comprehensive and robust authentication ecosystem on the Internet. This empowers protocol designers to leverage its to meet custom security requirements across diverse application scenarios.

\subsection{HTTP Message Signature (RFC 9421)}
\label{def2}

RFC 9421 defines a mechanism for creating, encoding, and verifying digital signatures or message authentication codes (MACs) over selected component of HTTP requests and responses~\cite{backmanHTTPMessageSignatures2024}. It provides end-to-end message integrity, authenticity, and non-repudiation at the application layer, operates entirely independently of the underlying transport-layer security provided by TLS.

The protocol defines two main structured HTTP header fields:

$\bullet$ \textit{Signature-Input}: identifies which components of the HTTP message are covered by the signature and specifies the cryptographic parameters employed. It consists of a signature label and a signature parameters string. This field includes the \textit{key}, \textit{alg} and \textit{covered-components}, which are concatenated to construct the signature base.

$\bullet$ \textit{Signature}: carries the digital signature value associated with a particular label specified in the \textit{Signature-Input} header. The signature value is represented in Base64url encoding.

Besides standard HTTP headers, RFC 9421 defines a set of special components prefixed with the "@" symbol to capture metadata associated with an HTTP request (e.g., $@method$, $@target-uri$, $@authority$). Then the signer constructs a formatted string as the signature base by concatenating the name and value of each covered component, signs it using the cryptographic algorithm specified in \textit{alg} and the corresponding private key (or a shared secret in the case of HMAC). The resulting signature value is then placed in the \textit{Signature} header field.

During the verification phase, the verifier extracts the same components from the received message, reconstructs the signature base using the parameters provided in \textit{Signature-Input}, and validates the Signature header against the specified public key or shared secret.

\section{Incorporate JWC to JOSE Framework}
\label{sec:serialization}

\subsection{Compact Serialization and Header Specification}

A JWC consists of four fundamental components: the JOSE Header; the JWC Commitment; the JWC Selective Disclosure proof and the JWC Disclosed Claims. It encapsulates both the commitment, the selective disclosure proof and disclosed claims using standard JSON formats and base64url encoding. A JWC representation is formed by concatenating these three encoded components sequentially, delimited by period ('.') characters.:
\begin{gather*}
\mathrm{JWC}=\mathrm{Base64Url(UTF8(Header))}\parallel \mathrm{'.'} \parallel \\\mathrm{Base64Url(Commitment)}\parallel \mathrm{'.'} \parallel \mathrm{Base64Url(Proof)}\\\parallel \mathrm{'.'} \parallel \mathrm{Base64Url(Disclosed\ claims)}
\end{gather*}

The JWC header defines the scheme metadata necessary for a verifier to process the proof, which includes, but is not limited to, 1) \textit{alg} (algorithm) identifier: indicates the identifier of the specific cryptographic suite used to generate the commitment; 2) \textit{pp} (public parameters) field: denotes the essential parameters required for the execution of the proof verification(e.g.generator of multiplication group); 3) \textit{type}: typically set to "JWC" or an application-specific media type (e.g., "application/jwc+json"), serves to prevent parsing ambiguity; 4) \textit{jwk}(optional filed): the commit key that corresponding to the key used to generate the JWC. 

\subsection{Producing and Verifying JWC}

To create a JWC, one needs to execute steps as following:

1. Creates a JWC Header containing the desired commitment parameters (e.g., the \textit{alg} specifying the commitment scheme, such as Pedersen or SHA256-commit) and the public parameters $pp$ ;

2. Compute the base64url encoded representation of UTF-8 encoded JWC Header;

3. Guided by the commitment algorithm specified in the JWC header, generates a cryptographically secure blinding factor (i.e., randomness). The bit-length of the blinding factor MUST strictly conform to the algorithm's specifications;

4. Preprocesses the JSON payload to be committed (e.g., by applying appropriate padding schemes); Computes the commitment $C$ over the JSON payload and blinding factor using the specified commit algorithm. 

5. Computes the base64url encoded representation of the Commitment $C$.

6. Upon receiving the selective disclosure requests, specified via keys or indices, from the verifier, generates the valid selective disclosure proof $\pi$.

7. Computes the base64url encoded representation of $\pi$ and disclosed claims.

8. Constructs the final Encoded JWC string by concatenating the encoded components,  separated by a period ('.') character.

The JWC verification evaluates the validity of the generated proof with respect to the original commitment. If any of the following steps fails, the verification MUST abort, and the presented proof MUST be rejected:

1. The Encoded JWC Header, Commitment $C$, Proof $\pi$ MUST be successfully base64url decoded, strictly enforcing the restriction that no padding characters are used. And the JWC Header MUST be validated as completely well-formed JSON syntax.

2. The commitment scheme parameters indicated in the JWC Header MUST be supported by the verifier. The public parameters MUST conform to the scheme specification.

3. After parsing the submitted selective disclosure proof $\pi$ and the corresponding subset of disclosed claims, executes the verification algorithm using the public parameters $pp$ to check whether to accept the proof. 

4. If all the check pass, outputs \textit{accept}; otherwise, the verification returns $\textit{reject}$ and aborts the session.

\section{Security Analysis of JDC}
\label{sec:JDCSecurity}

\subsection{Cryptographic Assumptions}

The properties of JSON scheme and JDC protocol relies on the following standard cryptographic hardness problem:

\textbf{$P_1$:EUF-CMA Security of the Digital Signature Scheme:} We assume the digital signature scheme employed by the Issuer achieves existential unforgeability under chosen-message attacks. This implies that no PPT adversary can successfully forge a valid message-signature pair for a novel message with a non-negligible advantage.

\textbf{$P_2$: Discrete Logarithm Assumption (DL):} Let $\mathbb{G}$ be a multiplicative cyclic group of prime order $p$ with generators $h, g \in \mathbb{G}$. For a randomly chosen $x \in \mathbb{Z}_p$, it is computationally hard for any PPT adversary to compute $x$ given only $h$ and $g = h^x$.

\textbf{$P_3$: Collision Resistance of Hash Functions:} It is assumed that the cryptographic hash function $H:\{0,1\}^* \to \{0,1\}^n$ and the mapping function $\mathsf{MapToGroup}: \{0,1\}^* \to \mathbb{G}$ are collision-resistant. That is, the probability of finding $x \neq y$ such that $H(x) = H(y)$ is negligible.

\subsection{Unforgeability (\cref{thm:unforge})}

\noindent \textbf{Security model.} We define a game $\mathrm{Exp}_{\mathcal{A}}^{EUF-CMA}(1^\lambda)$ between a challenger $\mathcal{C}$ and a PPT adversary $\mathcal{A}$ as Figure 6, where $\lambda$ is the security parameter. Let $\mathcal{Q}_C$ denote the set of all commitments queried by $\mathcal{A}$.

\begin{figure}[htb]
\centering
\resizebox{\columnwidth}{!}{
\fbox{
\renewcommand{\arraystretch}{1.1} 
$
\begin{array}{l c l}
      \mathcal{C} & & \mathcal{A} \\
(pk,sk)\leftarrow \mathrm{KeyGen}(1^\lambda); & & \\
pp \leftarrow \mathrm{Setup}(1^\lambda,n) & \xrightarrow{\quad (pk, pp) \quad} & \\
& & \\
C_i \leftarrow \mathrm{Commit}(pp,\{v_{i,1},\cdots,v_{i,n}\}) & \xleftarrow{\quad T_i = (v_{i,1}, \cdots,v_{i,n}) \quad} & \text{commit \& sign queries} \\
\sigma_{C_i}\leftarrow \mathrm{Sign}(sk,C_i) & \xrightarrow{\quad C_i,\sigma_{C_i} \quad} & \text{upate} \mathcal{Q}_C\\
& & \\
& \xleftarrow{\quad pr^*=\{C^*,\sigma^*,\{v_i^*\},\pi^*\} \quad} & \text{forgery proof}  \\
\end{array}
$
}
} 
\caption{The unforgeability game between a challenger $\mathcal{C}$ and an adversary $\mathcal{A}$.}
\label{figure 1.}
\end{figure}

The probability of $\mathcal{A}$ winning the game  denotes as $\mathbf{Adv}_{\mathsf{scheme}}^{euf}(\mathcal{A})$.
\begin{theorem}
The JDC scheme achieves unforgeability in the Random Oracle Model (ROM) under the assumptions $P_1$, $P_2$ and $P_3$. For any PPT adversary $\mathcal{A}$, its advantage in forging a valid credential satisfies: $$Adv_{JDC}^{EUF-CMA}(\mathcal{A}) \le Adv_{Sig}^{EUF-CMA}(P_1) + Adv_{DL}^{Bind}(P_2) + Adv_{Hash}^{CR}(P_3)$$
\end{theorem}
\begin{proof}
Any valid forgery from $\mathcal{A}$ inherently falls into one of following three disjoint categories which constitute a reduction to breaking an underlying cryptographic assumption.

Category 1 (Signature Forgery): $\mathcal{A}$ outputs a valid proof for a commitment $C^*$ that was never signed by $\mathcal{O}_{\text{sign}}$ (i.e., $C^* \notin \mathcal{Q}_C$). Since the underlying signature scheme is assumed to be EUF-CMA secure, the probability of a successful signature forgery, bounded by $Adv_{Sig}^{EUF-CMA}(P_1)$, is negligible.

Category 2 (Commitment Forgery): $\mathcal{A}$ forges a commitment $C^* \in \mathcal{Q}_C$ that was signed by the issuer, while there exists at least one value $v_{j}^*$ and $v_{j}$ in the disclosed set $ I$ that does not match the corresponding value in the original JSON text. If $\mathcal{A}$ successfully generates the same commitment $C^*$ for two distinct values $v_j$ and $v_j'$, this implies $$h^z\cdot g_j^{H(v_j)}\prod_{i\neq j}g_{i}^{H(v_{i})}=h^{z'}\cdot g_j^{H(v_j')}\prod_{i\neq j}g_{i}^{H(v_{i})}$$ which implies $\mathcal{A}$ can solve the discrete logarithm (DL) problem in polynomial time, then breaking the binding property of the commitment scheme. Therefore, under the given assumption, the probability of a successful commitment forgery $Adv_{DL}^{Bind}(P_2)$ is negligible.

Category 3 (Proof Forgery): $\mathcal{A}$ attempts to forge a proof by corrupting the path-tree of original JSON text, such as moving a correct disclosed value $v_j$ to an invalid path to forge the path mapping. If $\mathcal{A}$ convinces the verifier that $v_{k_i}$ belongs to $path_j$ (where $j\neq j'$), it implies that $\mathcal{A}$ has found two distinct structural paths compute as $p_{j}=Hash(path_{j})$ and $p_{j'}=Hash(path_{j'})$, makes $\mathrm{MapToGroup}(p_j)=\mathrm{MapToGroup}(p_{j'})$, which directly lead to a collision in the hash function $H$ or $\mathrm{MapToGroup}$. Therefore, the probability of a successful proof forgery $Adv_{Hash}^{CR}(P_2)$ is negligible.

These three categories above cover all possible forgery methods that lead to $\mathcal{A}$ winning the game, and the probability of each case is upper-bounded by $P_1$, $P_2$ and $P_3$. Therefore $$Adv_{JDC}^{EUF-CMA}(\mathcal{A}) \le \mathrm{negl}(\lambda)$$It concludes that the JDC scheme achieves unforgeability.
\end{proof}
\subsection{Zero-Knowledge (\cref{thm:zk})}

The zero-knowledge property of the \textbf{SD-JWCom} scheme ensures that when a verifier receives a proof $\pi$ and the disclosed attributes $\{v_j\}_{(j \in  I)}$, the verifier learns nothing about the values of the undisclosed attributes $\{v_i\}_{i \notin  I}$ and their structural path in origin JSON text, or the random value $z$ used to construct the proof. 

In order to prove the zero-knowledge property of JDC scheme, we first construct a simulator $\mathcal{S}$ for selective disclosure phase. Given the commitment $C$, the disclosure set $ I$, and the selectively disclosed values with their paths $\{(v_j, path_j)\}_{\{j \in  I\}}$:
\begin{enumerate}
    \item The simulator $\mathcal{S}$ samples elliptic curve point $C_r'\xleftarrow{\$} \mathbb{G}$;
    \item $\mathcal{S}$ samples $\beta',s',e',e_1'\xleftarrow{\$} \mathbb{F}_q$ and compute $e_2'=e'-e_1'\pmod q$;
    \item According to the verification equation back-calculates $\alpha_1'= h^{\beta'}\left( C^{-1}\cdot C_r'\cdot\prod_{j \in I} g_j^{H(v_j)} \right)^{e_2'}$ and $\alpha_2'=h^{s'}\cdot k^{-e_1'}$;
    \item Then $\mathcal{S}$ programs the random oracle $H$ at the specific point to match the sampled challenge $e'$: $$H(\mathrm{ctx}||\alpha_1'||\alpha_2'):= e'$$ Outputs $\pi_{sim}=(\beta',s',e',e_1',C_r',\{v_j,path_j\}_{j\in I})$ and the final simulated transcript is defined as $tr_{sim}=(k,\pi_{sim})$.
\end{enumerate}

\begin{theorem}
In the selective disclosure phase of the JDC scheme, the transcript $\mathrm{tr}_{real}$ generated by the real protocol and the transcript $\mathrm{tr}_{sim}$ produced by the simulator are probabilistically indistinguishable.
\end{theorem}
\begin{proof}
In the real protocol, $C_r$ is masked by $h^{z_2}$ (where $z_2$ is uniformly distributed in $\mathbb{F}_q$), which renders $C_r$ uniformly distributed in $\mathbb{G}$. The honest Holder uniformly selects a blinding factor $r$ at random and computes $\alpha \leftarrow h^{r}$. Subsequently, $e_1,r,s$ is randomly sampled by the honest verifier, $\alpha_1$, $\alpha_2$ and $\beta$ are deterministically computed and acting as one-time pad; $e$ is the output of the random oracle $H$ (uniformly distributed in $\mathbb{F}$), and $e_2$ is determined as $e-e_1 \pmod q$. In the case of simulator: $\mathcal{S}$ independently and uniformly chooses $\beta',e',e_1',s'$ and $C_r'$ at random. Due to the algebraic properties of the group $\mathbb{G}$, the value $\alpha_1'$ derived in reverse from the verification equation are also distributed uniformly at random over $\mathbb{G}$. For any polynomial-time distinguisher $\mathcal{D}$, the probability distributions of the transcripts $\mathrm{tr}_{real}$ and $\mathrm{tr}_{sim}$ are identical; that is,$$|\mathrm{Pr}[\mathcal{D}(\mathrm{tr}_{real})=1]-\mathrm{Pr}[\mathcal{D}(\mathrm{tr}_{sim})=1]|\leq\mathrm{negl}(\lambda)$$
\end{proof}

\begin{theorem}
The credential of commitments leaks no information about the structure of any undisclosed data to an efficient adversary.
\end{theorem}
\label{theo}
\begin{proof}
According to the generation procedure of the path-tree, all the path of each value in origin JSON text is computed using the initial value $iv$ and the key values for $key_i[0]=iv$ and $l\in[0,d_i]$:$$p_i\leftarrow H(key_i[l]||p_i)$$where $d_i$ denotes the depth of $v_i$. Consider an adversary $\mathcal{A}$ that, given the public set of generators $pp=\{g_1,\cdots,g_n\}$ and the path of the disclosed claims, attempts to deduce the path information of any undisclosed value. $\mathcal{A}$ must complete the following two steps:

1. $\mathcal{A}$ is required to recover the preimage $p_i$ of $g_i$. Note that the mapping to the group is not a simple scalar multiplication. For example, standard Hash-to-Curve constructions operate by hashing the data into the elliptic curve field and then applying a deterministic mapping to the curve. Therefore, recovering $p_i$ from $g_i$ is computationally equivalent to inverting the underlying hash function. In a system with security parameter $\lambda$, the probability of succeeding in polynomial time is $\mathrm{negl}(\lambda)$.

2. Without knowledge of the depth $d_i$, $\mathcal{A}$ is also required to recover $p_i$ to both the intermediate path-node values and the specific keys. It also needs to break the preimage resistance of the cryptographic hash function $H$, the probability of succeeding remains $\mathrm{negl}(\lambda)$.

Owing to the one-wayness of the cryptographic primitives $\mathrm{MapTo}$ $\mathrm{Group}$ and $H$, any attempt to extract the path information from the public generator $g_i$ is computationally infeasible.
\end{proof}
\subsection{Non-transferability (\cref{thm:nontransfer})}

The Non-transferability of our scheme consist of Proof Non-transfer-ability and Credential Ownership Non-transferability. 

\begin{theorem}
Given that the SD.JCom.$\mathrm{SelectOpen}$ satisfies the Zero-Knowledge property. For any Probabilistic Polynomial-Time (PPT) simulator $\mathcal{S}$, the verifier cannot prove that the honest prover participated in the protocol by merely exhibiting the transcript $\mathrm{tr}=(k,\pi)$.
\end{theorem}
\begin{proof}
    The formal proof is represented in ~\cref{sec:anylsis}.
\end{proof}
\begin{theorem}
Given that the underlying commitment scheme satisfies binding, knowledge soundness and zero-knowledge property, the JDC protocol achieves non-transferability of ownership. Specifically, the probability of any PPT adversary $\mathcal{A}$ without knowing the core secret value $z$ can generate a valid proof is negligible.
\end{theorem}
\begin{proof}
Assume an adversary $\mathcal{A}$ without $z$ intercepts a valid credential $(C, \sigma_C, \{v_j\}_{j\in I})$ and attempts to generate the valid proof $\pi'$ under the verifier's challenge $k$. 

According to the knowledge soundness property of $\mathrm{SelectOpen}$ algorithm of SD-JCom, $\mathcal{A}$ can generate a valid proof with non-negligible probability, there exists a PPT knowledge extractor $\mathcal{E}$. By rewinding $\mathcal{A}$ to the point of the random oracle challenge and supplying two distinct hash results $e$ and $e'$ (where $e \neq e'$), $\mathcal{E}$ can extract a valid representation of the commitment $C$. Specifically, $\mathcal{E}$ outputs an extracted blinding factor $z'$ and attributes value $\{v'_i\}$ such that $C$ is perfectly reconstructed. Since the commitment scheme satisfies binding and zero-knowledge property, it is computationally infeasible to find a second valid $z'$ for $C$. Therefore, the extracted blinding factor $z'$ must identically equal the original blinding factor $z$ which is chosen by the honest owner $\mathcal{P}$ (i.e., $z'=z$). For the adversary $\mathcal{A}$ who does not possess $z$, the probability of $\mathcal{A}$ correctly outputting the exact $z \in \mathbb{F}_q$ is exactly $1/q$, which is strictly negligible. Thus, $\mathcal{A}$ cannot forge a valid proof. 
\end{proof}
\subsection{Replay Attack Resistance (\cref{thm:replay})}

Assume an adversary $\mathcal{A}$ is capable of eavesdropping and intercepting all the messages transmitted between the Holder and the Verifier. $\mathcal{A}$ attempts to reuse previously captured valid proof to act as the Holder to trick the Verifier.
\begin{theorem}
Under the cryptographic assumptions $P_2$ and $P_3$, the JDC scheme is resistant to replay attacks during both the issuance and the selective disclosure phases. The advantage $Adv_{JDC}^{\text{Replay}}(\mathcal{A})$ of any adversary $\mathcal{A}$ to succeed in a replay attack is negligible.
\end{theorem}
\begin{proof}
During the selective disclosure phase, assume an adversary $\mathcal{A}$ captures a proof $\pi_{\mathrm{old}}=(\beta,s,e,e_1,C_{r},\{v_j,path_j\}_{\{j\in I\}})$ from a previous session, where $\mathrm{ctx}$ corresponds to the challenge $k_{\mathrm{old}}$, the validity of $\pi_{old}$ implies that $e=H(\mathrm{ctx}_{\mathrm{old}}||\alpha_1||\alpha_2)$. When $\mathcal{A}$ attempts to replay this proof to an honest verifier $\mathcal{V}$, the verifier will generate a new challenge $k_{\mathrm{new}}$ that $k_{\mathrm{new}}\leftarrow h^{\tau_{\mathrm{new}}}$ ($\tau_{\mathrm{new}} \xleftarrow{\$}\mathbb{F}_q$) and $\tau_{new}\neq\tau_{\mathrm{old}}$, $\mathcal{A}$ needs to construct a valid $\mathrm{ctx}_{\mathrm{new}}$ to make the verification equation holds, then computes $\alpha_1$ and $\alpha_2$ using the equations defined in the protocol and checks whether the hash equation holds:$e\overset{?}{=}H(\mathrm{ctx}_{\mathrm{new}}||\alpha_1||\alpha_2)$. Under the cryptographic assumption $P_2$, the probability of generating the valid $\mathrm{ctx}_{\mathrm{new}}$ to pass the equation verification is negligible. Therefore, The advantage $Adv_{JDC}^{\text{Replay}}(\mathcal{A})$ of any adversary $\mathcal{A}$ to succeed in a replay attack is negligible.
\end{proof}

\noindent\textbf{Remark.} When transforming the selective disclosure protocol into a non-interactive protocol, we define the verifier's random challenge $\tau$ as its private key $sk_V$ and $k$ as its public key $pk_V$. To preserve the protocol’s resistance to replay attacks: the verifier samples a nonce and sends it alongside with $pk_V$ when initiating a selective disclosure request. The holder then embeds this nonce into the context as $\mathrm{ctx}=(pp,C, I,\{v_j\}_{j\in I},pk_V,nonce)$, with the remaining steps of the protocol executed as before. During verification, the verifier incorporates both the nonce it just sent and $pk_V$ into the context and then verifies the hash.

\section{Evaluation for JDC protocol}
\label{eval}

\begin{table}
  \label{tab:perf1}
  \begin{tabular}{lcccc}
    \toprule
    & Request & Commit & Ver.\&Sig. & Total \\
    \midrule
    Baseline & 0.23 ms & 5.35 ms & 5.46 ms & 11.0 ms \\
    LAN & 1.55 ms & 6.56 ms & 7.70 ms & 15.8 ms \\
    WiFi & 12.3 ms & 9.51 ms & 21.1 ms & 42.9 ms \\
    WAN1 & 55.7 ms & 18.0 ms & 71.4 ms & 145 ms \\
    WAN2 & 155 ms & 15.5 ms & 171 ms & 341 ms \\
    WAN3 & 306 ms & 17.6 ms & 350 ms & 674 ms\\
    \bottomrule
  \end{tabular}
  \caption{Latency for three phases of the Credential Issuance based on SD-JWCom in six different network environments. LAN, WiFi, WAN1, WAN2, and WAN3 denote networks with $(0.5\text{ ms},1\text{ Gbps})$, $(5\text{ ms},100\text{ Mbps})$, $(25\text{ ms},20\text{ Mbps})$, $(75\text{ ms},5\text{ Mbps})$, and $(150\text{ ms},1\text{ Mbps})$ latency-bandwidth configurations, respectively. All have 0\% packet loss, except WAN3, which additionally has 1\% packet loss.}
\end{table}

As shown in \Cref{tab:perf1}, We evaluated the credential issuance protocol under six network scenario, where the server responds to a request, the client selects a random $z$ and generates a commitment, and the server verifies the commitment then signs a signature. Under baseline conditions (zero injected latency), the overall protocol latency is merely 11.0 ms, consisting of 0.23 ms for the server response, 5.35 ms for the client's commitment computation and transmission, and 5.46 ms for the server's verification and signing. In a simulated poor \textit{Wide Area Network environment} (WAN3), the latency for these same phases sharply increases to 674 ms, an approximately 61-fold increase. The client's local commitment computation time remains consistently bounded between 5 and 18 ms regardless of network conditions, reflecting the deterministic CPU overhead of executing Ristretto255 \textit{multi-scalar multiplications} (MSM) over 100 attributes. Regarding storage overhead, the commitment $C$ is represented as a 32-byte compressed Ristretto255 point, and the resulting JWS signature is highly compact at 444 bytes. Overall, Our scheme exhibits low and stable computational overhead, with end-to-end latency being almost entirely determined by network round-trip time.


\bibliographystyle{plainurl}
\bibliography{reference1}

\end{document}